\makeatletter
\let\kernel@label\label
\makeatother
\documentclass[
reprint,
superscriptaddress,
nofootinbib,
 amsmath,amssymb,
 aps,
 pra,
]{revtex4-2}%

\usepackage[T1]{fontenc}
\usepackage{microtype}
\usepackage[pass]{geometry}
\usepackage{amsmath}
\usepackage{etoolbox}
\usepackage{float}
\usepackage{comment}
\makeatletter
\let\label\kernel@label
\let\ltx@label\label
\let\newfloat\newfloat@ltx
\let\float@end\float@end@ltx
\patchcmd{\document@inithook}
  {\@ifxundefined\newfloat}
  {\ifboolexpr{
    test {\ifdefequal{\newfloat}{\newfloat@ltx}} and
    test {\ifdefequal{\float@end}{\float@end@ltx}}
  }}
  {}
  {\PackageError{hfm}{Could not update the REVTeX float compatibility check}
    {Check the REVTeX and float package versions.}}
\makeatother
\usepackage{algorithm} %
\usepackage{algpseudocode} %
\algnewcommand{\Input}{\item[\textbf{Input:}]}
\algnewcommand{\Output}{\item[\textbf{Output:}]}
\makeatletter
\renewcommand{\fnum@algorithm}{ALGORITHM~\thealgorithm:}
\renewcommand{\floatc@ruled}[2]{\flushing{\@fs@cfont #1} #2\par}
\patchcmd{\@makecaption}
  {\let\\\heading@cr}
  {\let\\\heading@cr\let\glsunset\@gobble}
  {}
  {\PackageError{hfm}{Could not protect glossary entries in caption measurements}
    {Check the REVTeX caption implementation.}}
\patchcmd{\@makecaption}
  {\unhbox\@tempboxa}
  {\@make@capt@title{#1}{#2}}
  {}
  {\PackageError{hfm}{Could not typeset single-line captions}
    {Check the REVTeX caption implementation.}}
\makeatother
\usepackage{booktabs}
\usepackage{graphicx}%
\usepackage{dcolumn}%
\usepackage{bm}%
\usepackage{xfrac} %
\usepackage[HTML]{xcolor} %
\usepackage{mathtools} %
\usepackage{amssymb}
\usepackage{multirow}
\usepackage[normalem]{ulem}
\usepackage{svg}
\usepackage{textcomp}
\usepackage{makecell}
\usepackage{romannum}
\usepackage{siunitx} %
\usepackage{placeins}
\usepackage{capt-of}
\usepackage{hyperref}
\usepackage[nameinlink]{cleveref}
\usepackage{tabularx}
\usepackage{enumitem}
\usepackage{tikz}
\usetikzlibrary{arrows.meta,positioning,calc,fit,backgrounds,shapes.geometric,shapes.misc,decorations.pathreplacing,decorations.markings}

\newcommand{\bx}{\bm{x}}
\newcommand{\bv}{\bm{v}}
\newcommand{\bp}{\bm{p}}
\newcommand{\bz}{\bm{z}}

\definecolor{cite_color}{HTML}{114083}
\definecolor{url_color}{RGB}{153, 102,  0}
\hypersetup{
 colorlinks = true,
 citecolor = cite_color,
 linkcolor = url_color,
 urlcolor = black
}
\crefname{equation}{Equation}{Equations}
\creflabelformat{equation}{#2#1#3}
\crefrangelabelformat{equation}{#3#1#4--#5#2#6}
\crefname{section}{Section}{Sections}
\crefname{corollary}{Corollary}{Corollaries}
\crefname{proposition}{Proposition}{Propositions}
\crefname{appendix}{SI}{SI}
\crefname{subappendix}{SI}{SI}
\crefname{subsubappendix}{SI}{SI}
\crefname{theorem}{Theorem}{Theorems}
\crefname{figure}{Figure}{Figures}
\crefname{table}{Table}{Tables}
\crefname{algorithm}{Algorithm}{Algorithms}
\Crefname{conjecture}{Conjecture}{Conjectures}
\Crefname{definition}{Definition}{Definitions}
\Crefname{observation}{Observation}{Observations}
\Crefname{assumption}{Assumption}{Assumptions}
\Crefname{axiom}{Axiom}{Axioms}
\Crefname{case}{Case}{Cases}
\Crefname{claim}{Claim}{Claims}
\Crefname{conclusion}{Conclusion}{Conclusions}
\Crefname{condition}{Condition}{Conditions}
\Crefname{criterion}{Criterion}{Criteria}
\Crefname{exercise}{Exercise}{Exercises}
\Crefname{example}{Example}{Examples}
\Crefname{notation}{Notation}{Notations}
\Crefname{problem}{Problem}{Problems}
\Crefname{property}{Property}{Properties}
\Crefname{remark}{Remark}{Remarks}
\Crefname{solution}{Solution}{Solutions}
\Crefname{summary}{Summary}{Summaries}
\Crefname{motivation}{Motivation}{Motivations}
\Crefname{query}{Query}{Queries}

\newcommand{\figpanel}[2]{\cref{#1}\textbf{#2}}

\newcommand{\pos}{{\bx}}
\newcommand{\vel}{{\bv}}
\newcommand{\mvel}{{\bar{\bv}}}

\newcommand{\force}{{\boldsymbol{f}}}
\newcommand{\mforce}{{\bar{\boldsymbol{f}}}}
\newcommand{\mass}{{\boldsymbol{m}}}
\newcommand{\mom}{{\bp}}
\newcommand{\state}{{\bz}}
\newcommand{\s}{{\Delta s}}
\renewcommand{\t}{{\Delta t}}
\newcommand{\hamiltonian}{{\mathcal{H}}}
\newcommand{\potential}{{V}}

\newcommand{\hmap}{\Phi}
\newcommand{\hdisp}{\varphi}
\newcommand{\params}{{\boldsymbol{\theta}}}

\newcommand{\apos}{{t}}

\newlength{\maxwidth}
\newcommand{\algalign}[2]%
{\makebox[\maxwidth][c]{$#1{}$}${}#2$}

\definecolor{ForceMatching}{HTML}{477898}
\definecolor{SelfDistillation}{HTML}{7051BB}

\definecolor{PurpleIntense}{HTML}{926DFF}
\definecolor{PurpleSoft}{HTML}{C3B0FA}
\definecolor{RedIntense}{HTML}{EF7175}
\definecolor{RedSoft}{HTML}{F7B8BA}
\definecolor{BlueIntense}{HTML}{2876F4}
\definecolor{BlueSoft}{HTML}{8EB5F4}
\definecolor{CyanIntense}{HTML}{24DBFF}
\definecolor{CyanSoft}{HTML}{91EDFF}
\definecolor{YellowSoft}{HTML}{FDEABE}
\definecolor{GreySoft}{HTML}{787878}
\usepackage[acronym,nowarn,section,nogroupskip,nonumberlist,nolist,nolong]{glossaries}
\glsdisablehyper
\newglossaryentry{SDE}
{
  name={SDE},
  description={stochastic differential equation},
  first={stochastic differential equation (SDE)},
  plural={SDEs},
  descriptionplural={stochastic differential equations},
  firstplural={stochastic differential equations (SDEs)}
} 

\newglossaryentry{FF}
{
  name={FF},
  description={force field},
  first={force field (FF)},
  plural={FFs},
  descriptionplural={force fields},
  firstplural={force fields (FFs)}
} 
\newglossaryentry{MLFF}
{
  name={MLFF},
  description={machine-learned force field},
  first={machine-learned force field (MLFF)},
  plural={MLFFs},
  descriptionplural={machine-learned force fields},
  firstplural={machine-learned force fields (MLFFs)}
}
\newacronym{ML}{ML}{machine learning}
\newacronym{QM}{QM}{quantum mechanical}
\newacronym{BG}{BG}{Boltzmann generator}
\newacronym{MD}{MD}{molecular dynamics}
\newacronym{CG}{CG}{coarse-graining}
\newacronym{JS}{JS}{Jensen-Shannon}
\newacronym{PMF}{PMF}{potential of mean force}
\newacronym{MCMC}{MCMC}{Markov chain Monte Carlo}
\newacronym{TICA}{TICA}{time-lagged independent component analysis}
\newacronym{PWD}{PWD}{pairwise distance}
\newacronym{DFT}{DFT}{density functional theory}

\begin{document}

\title{Molecular Dynamics with Universal Hamiltonian Flow Maps Across Chemical Space}

\author{
Winfried Ripken$^{*\mkern1mu 1,2}$, Michael Plainer$^{*\mkern1mu 1,2,3,4}$, Gregor Lied$^{*\mkern1mu 1,2,4}$, J. Thorben Frank$^{5}$, Max Eissler$^{1,2}$, \\
Oliver T. Unke$^{6}$, Frank No\'{e}$^{\dagger\mkern1mu 3,5,7}$, Klaus-Robert M\"uller$^{\dagger\mkern1mu 1,2,8,9,10}$, Stefan Chmiela$^{\dagger\mkern1mu 1,2}$\\[2mm]
\small $^1$Technical University of Berlin \quad $^2$BIFOLD Berlin \quad $^3$Free University of Berlin \quad $^4$Zuse School ELIZA\\
\small $^5$Microsoft Research AI4Science \quad $^6$Google DeepMind \quad $^7$Rice University \quad $^8$Google Research \\
\small $^9$Korea University \quad $^{10}$MPI for Informatics, Saarbr\"ucken\\[2mm]
\small $^*$ These authors contributed equally to this work. \\
\small $^\dagger$ Correspondence to: \href{mailto:franknoe@microsoft.com}{franknoe@microsoft.com}; \href{mailto:klaus-robert.mueller@tu-berlin.de}{klaus-robert.mueller@tu-berlin.de}; \href{mailto:stefan@chmiela.com}{stefan@chmiela.com}
}
\noaffiliation

\begin{abstract}
Machine-learned force fields (MLFFs) have substantially reduced the cost of predicting quantum-mechanical forces, yet molecular dynamics remains limited by the need for sequential femtosecond integration steps. Here, we show that the same static datasets used to train general-purpose MLFFs suffice to train a transferable, large-timestep \emph{molecular propagator}, without generating reference trajectories. Our approach learns universal \emph{Hamiltonian flow maps} (UHFMs) by combining instantaneous force matching with temporal self-consistency across integration timesteps. Trained on nearly four million static structures and quantum-mechanical force labels, a single UHFM generalizes across molecular systems, conformations and a continuous range of integration timesteps without per-system fine-tuning. At timesteps of $25\,\mathrm{fs}$, our model closely reproduces conformational populations and transition statistics of conventional MLFF simulations and achieves $27\times$ higher throughput than a state-of-the-art MLFF for a system of 192,000 atoms. The same UHFM model captures complex biomolecular processes, including protein–ligand dissociation. By varying the timestep, simulations can automatically fast-forward through metastable states and slow down to resolve molecular events of interest in greater detail. Thus UHFMs enable learning of transferable finite-time dynamics. Our approach opens a scalable path to accelerating long-timescale molecular simulations.
\end{abstract}

\maketitle
\setcounter{page}{1}
\renewcommand{\thepage}{\arabic{page}}

\section{Introduction}
\Gls{MD} reveals how the motions of individual atoms give rise to molecular structure, dynamics and function. Its reach, however, is limited by a mismatch between the timescales simulations must resolve and those of the processes they seek to explain~\cite{hollingsworth2018molecular,bonneau2026breaking}. Conventional \gls{MD} simulations integrate the equations of motion using femtosecond timesteps to resolve the fastest molecular vibrations, whereas processes such as conformational transitions, ligand binding, and protein folding can occur over microseconds to seconds -- a separation of up to fifteen orders of magnitude~\cite{hollingsworth2018molecular,diez2025transferable}.
Bridging these timescales requires accurate and computationally efficient force evaluations over vast numbers of sequential integration steps.
\Glspl{MLFF} have substantially reduced the computational cost of molecular simulations at \emph{ab-initio} accuracy~\cite{unke2021machine,keith2021combining,noe2020ml4ms}, replacing steep polynomial scaling with approximately linear scaling in the number of atoms. Closing the remaining efficiency gap to classical force fields has become a major focus of recent research~\cite{xie2023ultra,frank2024euclidean,futterer2026atomwise,passaro2023reducing,park2024scalable,luo2024enabling,bharadwaj2025efficient,kabylda2026so3lr,unke2024e3x,pelaez2024torchmd,johansson2025lammps,ekstrom2023accelerating,amin2025towards,oh2026lightweight}.

Yet, faster force evaluation does not remove the need for femtosecond temporal resolution, leaving the number of sequential integration steps as an independent computational limitation~\cite{noe2020ml4ms,bonneau2026breaking}. To this end, so-called machine-learned \emph{propagators} offer a complementary way to accelerate \gls{MD} by predicting the cumulative effect of many conventional integration steps in a single update~\cite{zheng2021learning,winkler2022high,thiemann2025forcefree,bigi2025flashmd,bigi2025learning,thompson2026atom,spies2026simulating}. By approximating the underlying Hamiltonian dynamics, deterministic propagators retain the flexibility to combine molecular propagation with standard thermostats. This distinguishes them from probabilistic approaches that directly model molecular transitions, typically much beyond the chaotic horizon~\cite{klein2023timewarp,schreiner2023ito,diez2025transferable,bowen2024generative,mccallum2026langevin,hassan2026kolmogorov,gastegger2026bioemu2} or sample thermodynamic equilibrium distributions~\cite{noe2019boltzmann,bioemu2025,gastegger2026bioemu2}.
\begin{figure*}[t]
    \centering
    \includegraphics[width=1.0\linewidth]{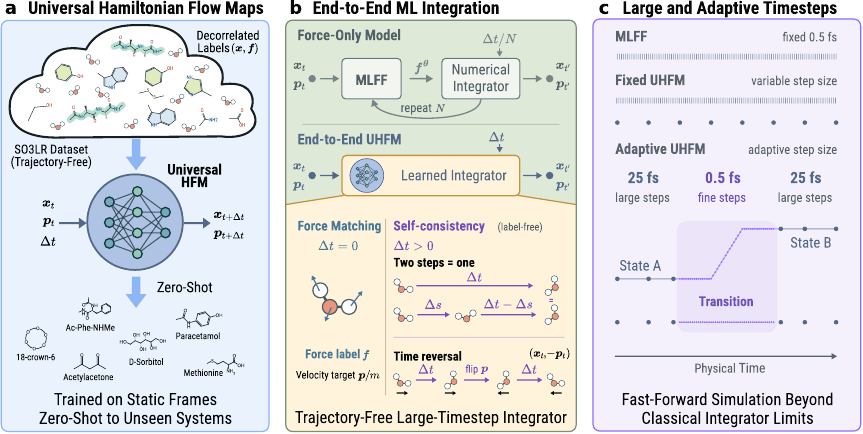}
    \caption{Universal Hamiltonian flow maps and their capabilities.%
    \ \textbf{(a)}~A single UHFM is trained on decorrelated molecular configurations and instantaneous force labels from the SO3LR dataset and applied to unseen systems without per-system fine-tuning.%
    \ \textbf{(b)}~Conventional integration alternates between force evaluation and small integration steps. A UHFM advances positions and momenta over a larger interval $\t$ in one forward pass. Force matching at $\t = 0$ anchors the instantaneous dynamics, while self-consistency at $\t > 0$ enforces agreement between one update and two shorter updates, enabling training without temporally paired states. An additional time-reversal loss encourages the model to retrace each step when the momenta are reversed.%
    \ \textbf{(c)}~The timestep is a runtime input that can exceed classical integration limits and remain fixed or be varied during simulation. Adaptive propagation uses large steps within metastable states and small steps to resolve transitions.}
    \label{fig:overview}
\end{figure*}
Existing \gls{ML}-based propagators typically learn finite-time molecular evolution from temporally paired molecular states. While effective, this shifts the computational burden of small-timestep integration from inference to training-data generation, fundamentally limiting the chemical coverage of learned propagators. Current approaches are often restricted to individual systems~\cite{thiemann2025forcefree}, and extending chemical coverage is particularly challenging at \emph{ab-initio} quality, with a recent effort covering only 80 compounds~\cite{thompson2026atom}. Reference trajectories can alternatively be generated with a pretrained \gls{MLFF}, albeit at the cost of teacher bias and substantial computational expense (e.g., $20{,}000$ GPU hours for just $10{,}000$ starting structures in Ref.~\cite{bigi2025flashmd}). Scaling either approach to millions of structures in the datasets that have enabled \glspl{MLFF} to generalize across chemical space~\cite{hoja2021qm7,eastman2023spice,eastman2024spice2,ganscha2025qcml,levine2025open} thus remains prohibitively expensive. The reliance on reference trajectories has therefore prevented learned propagators from following the same path as MLFFs towards chemical transferability.

Here, we show that transferable models of finite-time molecular evolution can be learned directly from the instantaneous equations of motion. Building on the formulation of Hamiltonian flow maps~\cite{ripken2026learning}, we introduce a \emph{trajectory-free objective} that combines instantaneous force matching with self-distillation across timesteps.
While force matching anchors the infinitesimal evolution to Hamilton’s equations, self-distillation exploits the temporal compositionality of the underlying dynamics: a single large propagation step should reach the same molecular state as two successive smaller steps. The model thus provides its own supervision for finite-time propagation.
We can thereby repurpose large-scale \gls{MLFF} datasets containing millions of quantum-mechanically labeled geometries to learn finite-time dynamics {\em without} generating reference trajectories. Using nearly four million quantum-mechanically labeled molecular configurations~\cite{kabylda2025molecular}, we train a single \emph{universal Hamiltonian flow map} (UHFM) that generalizes across (1) chemical space, (2) conformational space, and (3) integration timestep (\figpanel{fig:overview}{a,b}). Whereas general-purpose \glspl{MLFF} achieve the first two~\cite{anstine2024aimnet2,kabylda2025molecular,kovacs2025mace,levine2025open,wood2026family,batatia2026mace,kabylda2026so3lr},
UHFMs extend this notion of transferability to the temporal dimension, enabling propagation over a continuous range of timesteps from sub-femtosecond intervals to $25\,\mathrm{fs}$.

We establish the chemical transferability of our UHFM across 40 molecules spanning seven chemical classes, including 28 molecules absent from the training dataset. Using $50$-fold larger integration timesteps, average deviations in conformational populations and transition statistics remain smaller than those between two conventional \glspl{MLFF}. This reduction in integration steps translates into a $27$-fold increase in simulation throughput relative to a general-purpose \gls{MLFF} for a liquid-water system containing $192{,}000$ atoms.
Continuous timestep conditioning allows simulations to fast-forward through metastable states and slow down to resolve individual proton transfers and conformational transitions (\figpanel{fig:overview}{c}). Our UHFM is also compatible with established enhanced sampling techniques such as temperature replica exchange~\cite{sugita1999replica}. Finally, we demonstrate transferability to increasingly complex molecular systems, capturing helix formation in capped $\mathrm{Ala}_{15}$, protein–ligand dissociation and molecular transport in explicit solvent.
By extending transferable learning from instantaneous interactions to finite-time dynamics, our framework turns existing large-scale quantum-mechanical datasets into a foundation for accelerating molecular simulations across chemical space and time.

\section{Results}

\subsection{Universal Hamiltonian Flow Maps}

To serve as a universal \gls{ML} propagator, a model must generalize across chemical and conformational space on par with universal \glspl{MLFF} while in addition advancing molecular states over a continuous range of timesteps, from sub-femtosecond scales up to tens of femtoseconds. We introduce universal Hamiltonian flow maps, which are designed to meet these requirements. Given atomic positions $\pos_t$, momenta $\mom_t$, and any timestep $\t \in (0, \t_{\max}]$, a UHFM $\hmap_\params$ predicts $(\pos_{t+\t}, \mom_{t+\t})^\top$ in one forward pass,
\begin{equation}
    \hmap_\params(\pos_t,\mom_t,\t)
    = \begin{pmatrix} \pos_t \\ \mom_t \end{pmatrix}
    + \t\,\hdisp_\params(\pos_t,\mom_t,\t).
    \label{eq:md-operator-results}
\end{equation}
Here, the neural network $\hdisp_\params$ predicts the velocities and forces averaged over $\t$. Because $\t$ is a continuous input, we can use the same model at any timestep up to $\t_{\max}$, either keeping the timestep fixed for high-throughput sampling or varying it along a trajectory. In Langevin simulations, the UHFM replaces the deterministic propagation step of a splitting integrator (\cref{sec:methods}).

\textbf{Learning dynamics without trajectories.}
We train $\hmap_\params$ directly from static configurations $\pos$ and instantaneous force labels $\force$ available in standard \emph{ab initio} \gls{MLFF} datasets. The two central terms of our trajectory-free objective can be written %
as
\begin{align}
    &\mathcal{L}(\params,\pos,\force)
    = \mathbb{E}_{\mom,\t,\s}\biggl[\left\| \hdisp_\params(\pos,\mom,0) - \begin{pmatrix}\mom/\mass \\ \force\end{pmatrix} \right\|_2^2 \label{eq:hfm-loss-results} \\
    &\quad + \bigl\| \hmap_\params(\pos,\mom,\t)
    - \mathrm{sg}\bigl[\hmap_\params(\hmap_\params(\pos,\mom,\s),\t-\s)\bigr] \bigr\|_2^2\biggr], \nonumber
\end{align}
where $\mass$ denotes per-atom masses, $0 < \s < \t$, and $\mathrm{sg}[\cdot]$ is a stop-gradient operator. The first term matches $\hdisp_\params(\pos,\mom,0)$ to the instantaneous velocities and forces from Hamilton's equations, effectively embedding a direct-force \gls{MLFF} at $\t = 0$. The second term penalizes disagreement between one step of length $\t$ and two consecutive shorter steps of lengths $\s$ and $\t-\s$, bootstrapping accuracy from short intervals to long ones~\cite{song2023consistency,frans2025onestep,boffi2025build,boffi2025flow,geng2025mean,ripken2026learning} (\figpanel{fig:overview}{b}).
Momenta $\mom$ are sampled from Maxwell–Boltzmann distributions across temperatures, while the timesteps $\t$ and $\s$ are drawn independently of any reference trajectory.
We additionally introduce a time-reversal loss to constrain systematic propagation errors, such as artificial amplification or damping of vibrational modes, that self-consistency alone can miss (\cref{subsec:trc-objective}).

Our trajectory-free objective differs fundamentally from existing learned propagators such as \mbox{TrajCast}~\cite{thiemann2025forcefree}, \mbox{FlashMD}~\cite{bigi2025flashmd}, and related approaches~\cite{zheng2021learning,thompson2026atom,winkler2022high}, which fit simulated future states via a per-pair regression loss,
\begin{equation}
    \mathcal{L}_{\mathrm{traj}}(\params)
    = \left\| \hmap_\params(\pos_t,\mom_t,\t)
    - \begin{pmatrix} \pos_{t+\t} \\ \mom_{t+\t} \end{pmatrix} \right\|_2^2.
    \label{eq:traj-loss-results}
\end{equation}
Requiring \emph{temporally paired states} in \cref{eq:traj-loss-results} effectively shifts the small-timestep bottleneck to data generation and restricts models to the discrete timesteps used by the reference trajectories.

Using \cref{eq:md-operator-results,eq:hfm-loss-results}, we train a single UHFM with a Point Edge Transformer (PET)~\cite{pozdnyakov2023smooth} backbone for timesteps up to $\t_{\max}=25\,\mathrm{fs}$. PET is particularly well suited to our setting, having been used both for direct force prediction in \glspl{MLFF}~\cite{bigi2025dark} and for large-timestep propagation in FlashMD~\cite{bigi2025flashmd,spies2026simulating}. For training, we repurpose the \textsc{SO3LR} dataset~\cite{kabylda2025molecular}, originally assembled to train general-purpose \glspl{MLFF}. It comprises nearly four million \textsc{PBE0+MBD} structures~\cite{tkatchenko2012accurate,adamo1999toward} spanning protein fragments, small organic molecules, and non-covalent complexes~\cite{unke2024biomolecular,hoja2021qm7,medrano2024dataset,eastman2023spice,donchev2021quantum}. The same chemical and conformational diversity that enables transferable force prediction thus provides a basis for learning transferable dynamics.

\textbf{Transferable large-timestep simulations.}
Our primary reference is a force field trained on the same data with the same PET architecture (PET FF). To gauge variation between force fields, we also compare with the original SO3LR \gls{MLFF}~\cite{kabylda2025molecular,frank2024euclidean}.

\begin{figure*}[t]
    \centering
    \includegraphics{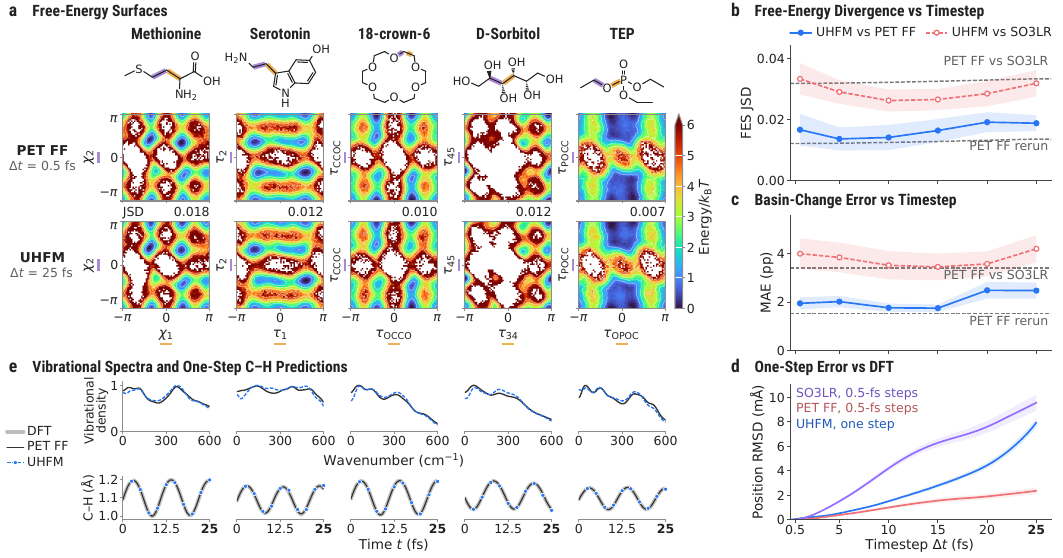}
    \caption{Transferability of our UHFM across organic molecules.%
    \ \textbf{(a)}~Projected free-energy surfaces for five held-out molecules using PET FF ($0.5\,\mathrm{fs}$) and our UHFM ($25\,\mathrm{fs}$).%
    \ \textbf{(b)}~Jensen--Shannon divergence (JSD) between projected distributions.%
    \ \textbf{(c)}~Mean absolute error in basin-change probability over $0.3$--$300\,\mathrm{ps}$ lags, in percentage points (pp; \cref{si:basins}). Gray lines in (b,c) compare PET FF with SO3LR and a same-seed rerun.%
    \ \textbf{(d)}~Cartesian root-mean-square deviation from \gls{DFT} after one UHFM step of length $\t$ or successive $0.5\,\mathrm{fs}$ force-field steps. Bands show standard errors of the means over 40 molecules in (b,d) and 35 in (c).%
    \ \textbf{(e)}~Mass-weighted vibrational spectra sampled every $25\,\mathrm{fs}$ (top) and single-step C--H bond predictions from a common initial state (bottom) for the molecules in (a).}
    \label{fig:transferability}
\end{figure*}

To probe chemical transferability, we apply our UHFM without per-system fine-tuning to 40 neutral, closed-shell organic molecules spanning seven chemical classes well represented in the SO3LR dataset. Of these, 28 are absent from training by exact molecular-graph matching, including all five molecules shown in \autoref{fig:transferability}. We thus primarily test transfer to new combinations of familiar chemical environments.

Because low force errors alone do not guarantee accurate simulations~\cite{fu2023forces}, we first investigate whether long-time simulations reproduce the reference conformational populations. For each molecule and method, we run five $2\,\mathrm{ns}$ replicas of OBABO Langevin dynamics at $500\,\mathrm{K}$ with a thermostat damping of $100\,\mathrm{fs}$. We integrate both force fields using velocity Verlet~\cite{swope1982computer} with a fixed timestep of $0.5\,\mathrm{fs}$ and vary the UHFM timestep across simulations from $1$ to $25\,\mathrm{fs}$. All 40 molecules pass our numerical stability and heavy-atom bond checks at every tested timestep (\cref{si:bio,si:bio-additional}).

Even when a single UHFM step replaces 50 force-field steps, the projected free-energy surfaces closely resemble those of PET FF (\figpanel{fig:transferability}{a}). We quantify this agreement using the Jensen--Shannon divergence (JSD) between the joint distributions of two molecular coordinates. The mean JSD varies little with timestep (\figpanel{fig:transferability}{b}). At $25\,\mathrm{fs}$, the mean JSD between our UHFM and PET FF is 0.0188 bits, closer to the discrepancy between repeated PET FF simulations (0.0136 bits) than to that between PET FF and SO3LR (0.0333 bits). Agreement remains similarly close even when restricting the comparison to the 28 held-out molecules (0.0171 bits).

\textbf{Conformational dynamics.}
Two trajectories can spend the same fraction of time in each basin yet move between basins on very different timescales. To assess whether our UHFM also reproduces these dynamics, we measure the probability that two frames separated by a lag $\tau$ occupy different basins. For the 35 out of the 40 molecules that have multiple basins on the PET FF free-energy surfaces (\cref{si:basins}), we compute the mean absolute difference in this probability across molecules and lags from $0.3$ to $300\,\mathrm{ps}$ (\figpanel{fig:transferability}{c}). At $25\,\mathrm{fs}$, our UHFM differs from PET FF by 2.48 percentage points, compared with 1.52 between repeated PET FF simulations and 3.41 between PET FF and SO3LR. Although discrepancies increase at the two largest timesteps, particularly at short lags, they remain smaller than those between the two conventional force fields across all tested timesteps.

\textbf{Short-time dynamics.}
These comparisons establish agreement in statistical observables, but they do not reveal how accurately a single UHFM step advances individual atoms. For each molecule, we therefore generate three $25\,\mathrm{fs}$ microcanonical reference trajectories using velocity Verlet at $0.5\,\mathrm{fs}$ with \gls{DFT} forces from FHI-aims~\cite{blum2009fhiaims}. From each initial state, we predict the positions at each elapsed time $\t$ in one UHFM step, while both force fields cover the same interval in $0.5\,\mathrm{fs}$ steps. The mean positional error relative to \gls{DFT} grows with elapsed time for all three models (\figpanel{fig:transferability}{d}). At $25\,\mathrm{fs}$, the error for the UHFM is $7.95\,\text{m\AA}$, more than three times that of PET FF ($2.37\,\text{m\AA}$) but below that of SO3LR ($9.56\,\text{m\AA}$).

Molecular vibrations illustrate the distinction between the length of a step and the motion we can resolve. For the five held-out molecules in \figpanel{fig:transferability}{e} (top), the UHFM captures the main features of the normalized, mass-weighted PET FF spectra~\cite{thiemann2025forcefree,spies2026simulating} over $0$--$600\,\mathrm{cm}^{-1}$ (\cref{si:bio} shows all 40 molecules). Sampling both trajectories every $25\,\mathrm{fs}$ limits the highest resolvable wavenumber, so fast vibrations such as C--H stretches can appear at lower frequencies in both spectra. Agreement between the sampled spectra therefore does not establish whether our UHFM reproduces the fast vibrations at their true frequencies.

To examine these vibrations directly, we query the same UHFM at shorter intervals from a common initial state. The predicted C--H bond lengths closely follow the \gls{DFT} reference over two vibrational periods (\figpanel{fig:transferability}{e}, bottom). While these individual predictions do not test coherence over successive large steps, they illustrate a key advantage of continuous-timestep conditioning: the temporal resolution can be chosen according to the molecular motion of interest. We next exploit this flexibility to adapt the timestep along a trajectory.

\subsection{Adaptive Control of Temporal Resolution} \label{sec:sec:temporal-resolution}

\begin{figure*}[t]\centering
    \includegraphics{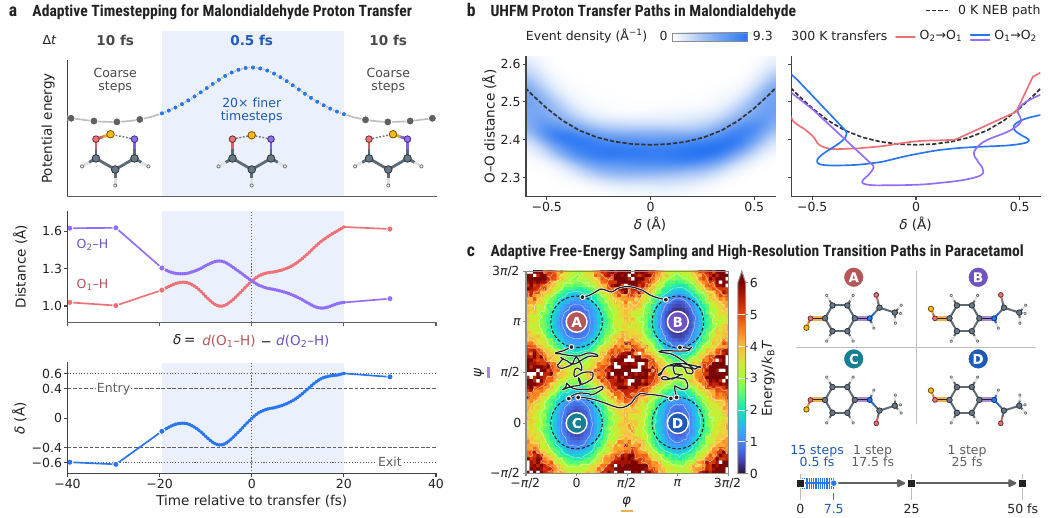}
    \caption{Resolving molecular transitions with adaptive timesteps.%
    \ \textbf{(a)}~Proton transfer in malondialdehyde. Our UHFM takes
    $10\,\mathrm{fs}$ steps in the bound wells and switches to
    $0.5\,\mathrm{fs}$ steps near the transfer. Each marker represents
    one integration step. Dashed lines indicate the switching thresholds
    for the difference $\delta$ between the two O--H distances.%
    \ \textbf{(b)}~Distribution of resolved proton transfers in the
    $(\delta,d_\mathrm{OO})$ plane at $300\,\mathrm{K}$ (left) and three
    individual transfer paths (right). The dashed line shows the
    $0\,\mathrm{K}$ minimum-energy path obtained with the nudged elastic
    band (NEB) method~\cite{jonsson1998nudged} using SO3LR.%
    \ \textbf{(c)}~Paracetamol free-energy surface in $(\varphi,\psi)$
    sampled every $25\,\mathrm{fs}$ and four transition paths resolved
    at $0.5\,\mathrm{fs}$ in the same simulations. The timeline illustrates how a single
    $17.5\,\mathrm{fs}$ step returns the trajectory to the uniform
    $25\,\mathrm{fs}$ sampling grid (black squares).
    Adaptive timestepping reduces the number of model evaluations
    by factors of $8.8$ for malondialdehyde and $3.2$ for paracetamol
    relative to uniform $0.5\,\mathrm{fs}$ integration.}
    \label{fig:rare_events}
\end{figure*}

Large timesteps allow us to simulate longer trajectories with fewer model evaluations. Yet events of particular interest, such as chemical reactions and conformational transitions, are often short compared with the time spent in metastable states. Whereas existing learned propagators~\cite{thiemann2025forcefree,bigi2025flashmd} are trained on a fixed timestep grid, our UHFM allows the timestep $\t$ to vary freely. Here, we use this flexibility to resolve individual transitions at arbitrarily fine temporal resolution while fast-forwarding through the remainder of the simulation.

\textbf{Resolving proton transfers.}
In malondialdehyde, a proton can remain bound to one of two oxygen atoms for hundreds of femtoseconds, yet the transfer itself takes only a few tens of femtoseconds. We follow the proton through the difference $\delta = d(\mathrm{O_1H}) - d(\mathrm{O_2H})$ between the two O--H distances. While the proton is bound to either oxygen, we take $10\,\mathrm{fs}$ steps. As the two O--H distances become comparable ($|\delta|<0.4\,\text{\AA}$ or $\delta$ changes sign), we switch to $0.5\,\mathrm{fs}$ steps to resolve the transfer before returning to large steps in the other well once $|\delta|>0.6\,\text{\AA}$ and at least $15\,\mathrm{fs}$ have elapsed at fine resolution (\figpanel{fig:rare_events}{a}).

Across five $2\,\mathrm{ns}$ trajectories at $300\,\mathrm{K}$, only $6.7\%$ of the simulated time requires fine temporal resolution. This reduces the number of model evaluations by a factor of $8.8$ relative to fixed-timestep integration at $0.5\,\mathrm{fs}$. Although crossings within large steps can only be detected retrospectively, in $1{,}390$ of the $1{,}533$ observed proton transfers, every crossing of $\delta=0$ occurs at a fine resolution. Widening the region in which we take fine steps could resolve more transfers at the cost of additional model evaluations.

\begin{figure*}[t]
    \centering
    \includegraphics{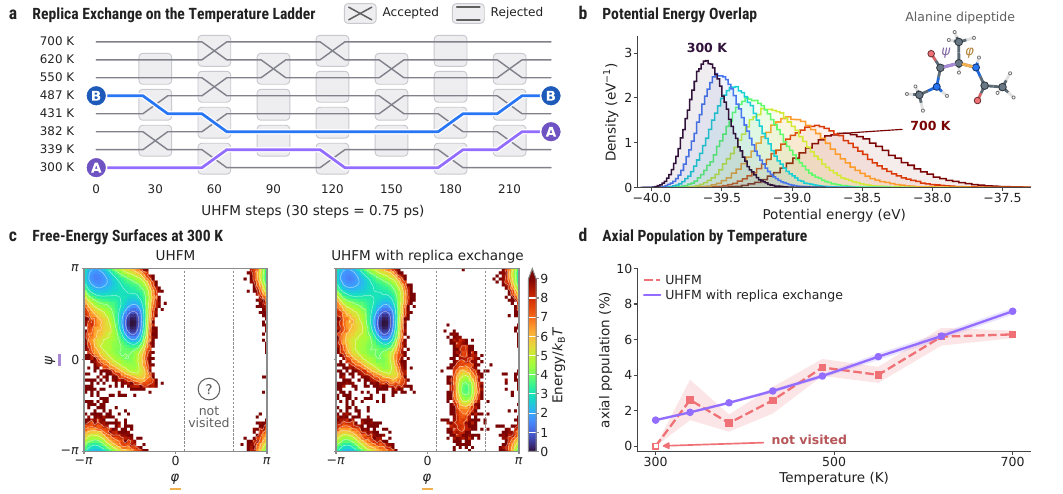}
    \caption{Combining large-timestep propagation with temperature replica exchange.%
    \ \textbf{(a)}~Schematic of temperature replica exchange. Colored lines trace two configurations as they move between temperatures through accepted exchanges. Exchanges between alternating pairs of neighboring temperatures are proposed every 30 UHFM steps ($0.75\,\mathrm{ps}$).%
    \ \textbf{(b)}~Potential-energy distributions of alanine dipeptide at the eight temperatures from $300$ to $700\,\mathrm{K}$. Overlap between neighboring distributions facilitates exchanges. The inset shows the backbone dihedral angles $\varphi$ and $\psi$.%
    \ \textbf{(c)}~Free-energy surfaces of alanine dipeptide in the $(\varphi,\psi)$ plane at $300\,\mathrm{K}$ without (left) and with replica exchange (right). Both simulations use our UHFM at $25\,\mathrm{fs}$. White regions were not visited and particularly the low probability mode is missed by 6 parallel replicas.%
    \ \textbf{(d)}~Population of the axial basin as a function of temperature, with and without replica exchange. Shaded regions indicate one standard error of the mean. For (c,d), we analyze the interval from $2.5$ to $25\,\mathrm{ns}$ across six independent repeats per condition.}
    \label{fig:replica_exchange}
\end{figure*}

\textbf{Free-energy landscapes and transition paths.}
For flexible molecules, we often want both the relative populations of conformations and the paths connecting them. While conformational minima can be located efficiently~\cite{pracht2024crest,riniker2015better,goedecker2004minima,frank2026sampling,hassan2024flow}, the minima alone tell us little about how a molecule moves between them. We use four minima of paracetamol in the $(\varphi,\psi)$ plane to select the timestep. We take $25\,\mathrm{fs}$ steps within a basin, switch to $0.5\,\mathrm{fs}$ steps beyond $0.8\,\mathrm{rad}$ from the nearest minimum and resume large steps within $0.65\,\mathrm{rad}$ of any minimum (\cref{si:exp-details-adaptive-timestep}).

To estimate the free-energy surface, we sample the trajectory at uniform intervals of $25\,\mathrm{fs}$, irrespective of the timestep used for integration. Whenever the molecule returns to a basin, we choose the first large step to cover the remaining time to the next grid point before resuming full $25\,\mathrm{fs}$ steps (\figpanel{fig:rare_events}{c}). We thus retain the fine temporal resolution of individual transition paths without overrepresenting regions in the free-energy estimate.

Across three $3\,\mathrm{ns}$ trajectories at $500\,\mathrm{K}$, we spend only $30\%$ of the simulated time at fine resolution, yet devote $95\%$ of our model evaluations to these areas. Although some transitions begin or end within a coarse step, the same simulations yield both a free-energy surface and hundreds of transition paths resolved entirely at $0.5\,\mathrm{fs}$, with $3.2$ times fewer model evaluations as $\t = 0.5\,\mathrm{fs}$.

\subsection{Combining Large Timesteps with \\Enhanced Sampling}
\label{sec:remd}

Large timesteps allow us to simulate longer trajectories, but even long trajectories can remain limited to a single metastable state. Enhanced sampling methods~\cite{bernardi2015enhanced} address this complementary problem by facilitating transitions between states. Our UHFM naturally composes with many enhanced-sampling schemes to accelerate exploration of free energy landscapes, and here, we combine our UHFM with temperature replica exchange \gls{MD} (REMD)~\cite{sugita1999replica} to explore alanine dipeptide conformations.

\textbf{Exchange between temperatures.}
At higher temperatures, molecules can more readily cross energy barriers separating metastable states. By exchanging configurations across temperatures, REMD allows low-temperature replicas to explore conformations that would otherwise be difficult to reach (\figpanel{fig:replica_exchange}{a}).

We simulate alanine dipeptide in vacuum at eight temperatures spaced geometrically from $300$ to $700\,\mathrm{K}$, using the same UHFM with a $25\,\mathrm{fs}$ timestep and a Langevin thermostat throughout. Every 30 steps ($0.75\,\mathrm{ps}$), we propose exchanges between neighboring temperatures using potential energies evaluated with SO3LR (\cref{si:remd}). The potential-energy distributions overlap substantially between neighboring temperatures (\figpanel{fig:replica_exchange}{b}), allowing us to accept $64\%$ of proposed exchanges.

\textbf{Sampling a rarely visited conformation.}
At $300\,\mathrm{K}$, alanine dipeptide spends most of its time in a few closely connected conformations. A less frequently visited basin ($0.3<\varphi<2.0\,\mathrm{rad}$) is separated from these by a free-energy barrier. To test whether replica exchange helps us sample this basin more reliably, we compare six independent simulations with and without exchange. In both cases, we analyze the first $25\,\mathrm{ns}$ of each trajectory, discarding the initial $2.5\,\mathrm{ns}$ as burn-in (\cref{si:remd}).
At $300\,\mathrm{K}$, none of the six simulations without exchange visits the rarely populated basin, whereas all six REMD simulations do (\figpanel{fig:replica_exchange}{c}). At higher temperatures, the basin becomes increasingly accessible even without exchange, although its estimated population generally varies more across independent simulations (\figpanel{fig:replica_exchange}{d}).
These results illustrate how large timesteps and enhanced sampling complement one another. By combining the two, we can simulate longer trajectories and make more effective use of the simulated time to explore the conformational landscape.

\subsection{Helix Formation in Capped Ala\texorpdfstring{$_{\mathbf{15}}$}{15}}
\label{sec:ala15}

\begin{figure}[!tb]
    \centering
    \includegraphics[width=\linewidth]{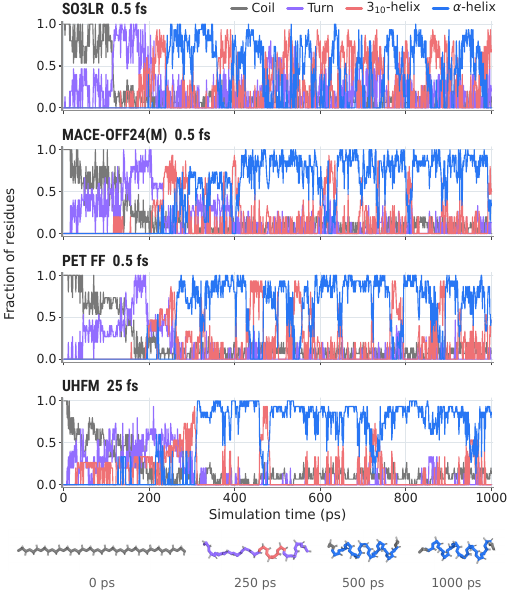}
    \caption{
    Folding of capped Ala$_{15}$ (Ac-Ala$_{15}$-NMe) at 300K in gas phase. Fraction of residues in turn, coil, $\alpha$-helix and 3$_{10}$-helix over 1\,ns of a single trajectory each, for SO3LR~\cite{kabylda2025molecular,frank2024euclidean}, MACE-OFF24(M)~\cite{kovacs2025mace}, PET FF at 0.5\,fs and our UHFM at 25\,fs. Bottom: example structures. 
    Secondary structure assignment was performed with the STRIDE algorithm~\cite{henning2004stride}.
    }
    \label{fig:ala15-result}
\end{figure}

Folding a peptide into an $\alpha$-helix requires coordinated changes in the backbone torsions of successive residues. To test whether our UHFM captures this collective motion, we simulate the gas-phase folding of capped $\mathrm{Ala}_{15}$ (Ac-Ala$_{15}$-NMe, 162 atoms), an established benchmark for \glspl{MLFF}~\cite{unke2024biomolecular,kovacs2025mace,kabylda2025molecular}. To this end, we use the same pretrained UHFM as in the preceding experiments, without any peptide-specific fine-tuning or explicit long-range interactions.
Starting from the fully extended structure, we perform a $1\,\mathrm{ns}$ simulation using a Langevin thermostat at $300\,\mathrm{K}$ and a timestep of $25\,\mathrm{fs}$. This simulation therefore requires only $40{,}000$ integration steps, compared to $2$~million at the $0.5\,\mathrm{fs}$ timestep used in the three reference \gls{MLFF} simulations. 
In agreement with the folding dynamics observed for SO3LR, MACE-OFF24(M) and PET FF, with our UHFM, the peptide folds via a ``wavy'' intermediate state into a helical form that oscillates between $\alpha$- and $3_{10}$-helices at a timestep 50 times larger than that used in the three reference simulations (\autoref{fig:ala15-result}). 
Nevertheless, we find that the exact folding times and number of oscillations differ between all four methods. Notably, for SO3LR, we observe more oscillations between the $\alpha$- and  $3_{10}$-helices than for the other three purely local models. Consistent with Ref.~\cite{kabylda2025molecular}, we attribute this to the explicit modeling of long-range interactions, whose integration into our UHFM is an interesting direction for future work.

\subsection{Scaling to Large Systems in Explicit Solvent}
\label{sec:comp}
\label{sec:explicit-solvent}

\begin{figure*}[t]
    \centering
    \includegraphics[width=\linewidth]{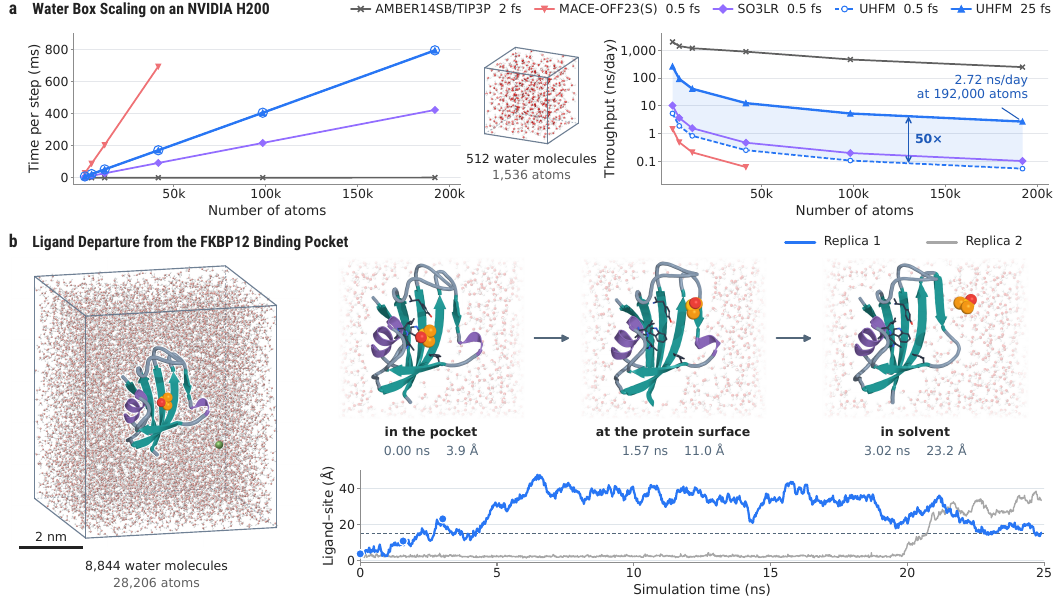}
    \caption{Scaling to large molecular systems in explicit solvent.%
    \ \textbf{(a)}~Wall-clock time per integration step (left) and trajectory throughput (right) for periodic water boxes containing $1{,}536$ to $192{,}000$ atoms on a single NVIDIA H200 GPU. Increasing the UHFM timestep from $0.5$ to $25\,\mathrm{fs}$ increases throughput 50-fold at nearly unchanged computational cost per step. The inset shows the smallest water box.%
    \ \textbf{(b)}~Separation of the original dimethyl sulfoxide (DMSO) atoms from the binding pocket of FKBP12 in two independent simulations. Snapshots follow the trajectory highlighted in blue, with circles marking the corresponding times. The horizontal dashed line indicates the distance threshold of $15$\AA{} after which we consider the ligand to be unbound.}
    \label{fig:comp-perf}
\end{figure*}

By learning interactions between local atomic environments, \glspl{MLFF} can generalize from small molecular fragments to systems containing hundreds of thousands of atoms~\cite{unke2024biomolecular,kabylda2025molecular,kovacs2025mace}. We investigate whether this principle extends from predicting instantaneous forces to propagating \gls{MD} over large timesteps. To this end, we first benchmark the computational performance of our UHFM on increasingly large water boxes and then apply it to two molecular systems in explicit solvent.

\textbf{Computational scaling.}
We simulate periodic boxes of liquid water containing $1{,}536$ to $192{,}000$ atoms at $300\,\mathrm{K}$ and a density of $1.004\,\mathrm{g/cm^3}$. We compare our UHFM with the classical force field AMBER14SB/TIP3P in OpenMM~\cite{jorgensen1983comparison,maier2015ff14SB,eastman2017openmm} and two \glspl{MLFF}, MACE-OFF23(S)~\cite{kovacs2025mace} and SO3LR~\cite{kabylda2025molecular}. We measure all timings on a single NVIDIA H200 GPU (\cref{si:perf}).
The wall-clock time per UHFM step increases approximately linearly with the number of atoms, consistent with the scaling of state-of-the-art MLFFs~\cite{kabylda2025molecular}, and remains nearly unchanged when we increase the timestep from $0.5$ to $25\,\mathrm{fs}$ (\figpanel{fig:comp-perf}{a}). Consequently, a 50-fold increase in timestep translates directly into a 50-fold increase in trajectory throughput. For the largest water box, containing $192{,}000$ atoms, a UHFM step costs about $1.9$ times as much as a SO3LR step. Nevertheless, by advancing the system 50 times as far per step, our UHFM reaches $2.72\,\mathrm{ns}$ per day, about 27 times the throughput of SO3LR at $0.5\,\mathrm{fs}$. The classical force field remains substantially faster, reaching $252\,\mathrm{ns}$ per day for the largest water box.

\textbf{A protein in explicit solvent.}
To test transferability to a solvated protein without fine-tuning, we simulate FKBP12 bound to dimethyl sulfoxide (DMSO) in $8{,}844$ water molecules ($28{,}206$ atoms in total). DMSO binds weakly to FKBP12, with an experimentally measured dissociation constant of $20\,\mathrm{mM}$~\cite{burkhard2000xray}. Previous unbiased \gls{MD} simulations have observed spontaneous dissociation on nanosecond timescales~\cite{huang2011unbinding}.
Starting from the bound complex, we run two $25\,\mathrm{ns}$ simulations at $310\,\mathrm{K}$ with a timestep of $15\,\mathrm{fs}$, achieving a throughput of $10.3\,\mathrm{ns}$ per day on a single NVIDIA H200 GPU. In both trajectories, the original ligand atoms leave the binding pocket after $2.8$ and $20.75\,\mathrm{ns}$ and remain outside for the remainder of the simulation (\figpanel{fig:comp-perf}{b}). Both trajectories exhibit unbinding of the intact DMSO ligand, consistent with previous MD simulations~\cite{huang2011unbinding}. Our UHFM thus makes it possible to follow protein--ligand dynamics in explicit solvent over tens of nanoseconds on a single GPU.

\textbf{Water transport through a molecular cavity.}
To explore the dynamics accessible over longer simulations, we consider $\beta$-cyclodextrin, a ring of seven glucose units whose central cavity allows water molecules to pass through. We simulate the molecule in $1{,}056$ water molecules ($3{,}315$ atoms in total) at $300\,\mathrm{K}$. Each of four $100\,\mathrm{ns}$ trajectories spans four million consecutive UHFM steps of $25\,\mathrm{fs}$.
Across the four trajectories, we observe $1{,}183$ complete passages of water molecules through the central cavity (\cref{si:fig:beta-cyclodextrin}). We count only passages during which the water molecule retains both hydrogens and the ring satisfies our geometric integrity criteria. On average, the cavity accommodates $4.2$ water molecules, comparable to the $4.6$ reported in previous molecular dynamics simulations~\cite{sandilya2020molecular}. As water molecules traverse the cavity, their average number of hydrogen bonds decreases from $3.45$ before entry to $2.75$ at the cavity midplane and recovers to $3.44$ upon exit, consistent with the reduced hydrogen bonding of confined water~\cite{sandilya2020molecular}. These simulations illustrate how large timesteps allow us to follow repeated molecular transport events over hundreds of nanoseconds using the same UHFM trained on static molecular configurations.

\section{Discussion}
Reaching scientifically relevant timescales with \gls{MD} requires reducing both the computational cost per integration step and the number of steps. General-purpose \glspl{MLFF} have substantially reduced the former by combining millions of individual quantum-mechanical calculations into a single transferable model of interatomic interactions~\cite{kabylda2025molecular,ganscha2025qcml,levine2025open}. Our work addresses the latter by extending transferable learning from instantaneous forces to finite-time molecular evolution.

The central insight of our work is that {\em transferable models of physical dynamics can be learned without temporally ordered training data}.
To achieve this, we draw on consistency learning in generative modeling, where models learn to replace a sequence of small denoising steps with a single larger step~\cite{song2023consistency,boffi2025flow,geng2025mean}. Namely, we apply this principle to the integration of physical equations of motion. Unlike in generative modeling, however, the objective is not to simply reproduce a target distribution, but to capture the evolution of the system in physical time. Building on Hamiltonian flow maps~\cite{ripken2026learning}, we anchor the instantaneous dynamics to Hamilton's equations and use the model's own predictions over shorter intervals to supervise longer ones. Temporal compositionality thus provides a source of self-supervision that would otherwise require explicit numerical integration. This allows us to learn large-timestep dynamics directly from existing quantum-chemical datasets, avoiding the costly generation of reference trajectories~\cite{bigi2025flashmd,thiemann2025forcefree,thompson2026atom,winkler2022high}. 
The underlying learning principle is not specific to molecular simulation but temporal compositionality is a general property of autonomous dynamical systems. This suggests that transferable propagators for other physical systems could in principle be learned from instantaneous information about their dynamics.

In molecular simulation, we find that our framework allows chemical transferability over large-timesteps similar to the universality in \glspl{MLFF}. Even when a single UHFM evaluation replaces 50 conventional integration steps, its deviations from a reference \gls{MLFF} in conformational populations and basin-change probabilities remain smaller on average than those between two conventional \glspl{MLFF}. This remarkable reduction in sequential steps yields substantial wall-clock acceleration over conventional \gls{MLFF} simulation and lets us simulate biomolecular systems with tens of thousands of atoms in explicit solvent {\em without system-specific fine-tuning}.

Beyond accelerating \gls{MD}, treating the timestep as a continuous input allows us to automatically adapt temporal resolution to the molecular process of interest. 
This decouples the temporal resolution of individual molecular events from the overall duration, allowing computational effort to be concentrated on transitions rather than the intervening periods spent in metastable states -- in other words computation is spent where it matters. This capability complements established enhanced sampling techniques~\cite{sugita1999replica}. 

Our training objectives encourage self-consistency and time reversibility. Complementing these objectives with explicit guarantees of energy conservation and symplecticity~\cite{bigi2025learning} could further improve long-time stability, while explicit long-range interactions~\cite{kabylda2025molecular, kabylda2026so3lr} and increasingly diverse training data could extend the applicability of UHFMs to more complex environments.

General-purpose \glspl{MLFF} have carried advances in quantum chemistry to molecular simulations across an increasingly broad chemical space. UHFMs extend the impact of these advances to significantly larger timescales over which molecular systems can be readily studied; here we demonstrated UHFMs for complex biomolecular processes. By bringing chemical transferability and temporal scalability together, our framework
extends the reach of existing quantum-mechanical datasets from predicting instantaneous interactions to understanding the cumulative dynamics that determine molecular properties and function.

\section{Methods} \label{sec:methods}
\subsection{Molecular Dynamics} 
For classical Hamiltonian systems, the Hamiltonian $\hamiltonian(\pos,\mom)$ determines the  evolution of the positions $\pos$ and momenta $\mom$ through Hamilton's equations of motion~\cite{goldstein2001classical}
\begin{equation}
    \dot{\pos}=\frac{\partial \hamiltonian(\pos,\mom)}{\partial \mom},\qquad
    \dot{\mom}=-\frac{\partial \hamiltonian(\pos,\mom)}{\partial \pos}.
    \label{eq:hamilton}
\end{equation}
In the context of molecular dynamics (MD) simulations, the molecular Hamiltonian is \textit{separable} and takes the form
\begin{equation}
    \hamiltonian(\pos,\mom) = \potential(\pos) + T(\mom)
    =\potential(\pos) + \sum_{i=1}^{N}\frac{\|\mom_i\|^2}{2m_i},
    \label{eq:md-hamiltonian}
\end{equation}
where $T(\mom)$ is the kinetic energy and $\potential(\pos)$ is the potential energy of the system. In this case, \cref{eq:hamilton} reduces to
\begin{equation}
    \dot{\pos}=\vel \coloneqq \frac{\mom}{\mass}, \qquad
    \dot{\mom}= \force \left( \pos \right) \coloneqq -\frac{\partial \potential(\pos)}{\partial \pos},
    \label{eq:md-hamilton}
\end{equation}
where the interatomic forces $\force(\pos)$ are typically obtained either from fast but approximate classical force fields~\citep{frenkel2002understanding} or highly accurate but computationally expensive quantum mechanical methods~\citep{tuckerman2000understanding}. Integrating \cref{eq:md-hamilton} over a finite-time interval $\t$ yields the exact time evolution
\begin{equation}
\begin{pmatrix}
\pos_{\apos + \t}\\
\mom_{\apos + \t}
\end{pmatrix}
=
\begin{pmatrix}
\pos_\apos\\
\mom_\apos
\end{pmatrix}
+
\int_\apos^{\apos + \t}
\begin{pmatrix}
\mom_\tau / \mass \\
\force \left( \pos_\tau \right)
\end{pmatrix}
\mathrm{d}\tau.
\label{eq:forward_hamiltonian_map}
\end{equation}
Conventional integrators approximate this integral through repeated force evaluations at small timesteps $\t$ on the order of femtoseconds, to resolve the fastest molecular vibrations and maintain numerical stability~\cite{hairer2006geometricbook,hollingsworth2018molecular}. Even if forces can be computed fast, the vast number of sequential steps required to reach long timescales places many biochemical processes out of practical reach~\citep{wang2025design}.

\subsection{Machine Learning Force Fields}

Machine learning force fields (MLFFs) allow for fast force evaluations near the accuracy of quantum mechanical methods by approximating the forces with a neural network $\force_\params(\pos)$~\cite{unke2021machine}. MLFFs are typically trained to minimize the squared error between predicted forces and \textit{ab-initio} force labels $\force(\pos)$ through \textit{force  matching}~\cite{unke2021machine,kabylda2025molecular,batzner2022e3,frank2022so3krates}
\begin{equation}
    \mathcal{L}_{\mathrm{FM}}(\params)
    =\mathbb{E}_{\pos,\force}
    \left[\left\|\force_\params(\pos)-\force(\pos)\right\|^2\right].
    \label{eq:force-matching-loss}
\end{equation}
Unlike trajectory matching in \cref{eq:traj-loss-results}, force matching does not require temporally paired states, so training configurations can be chosen independently to span diverse chemical environments and conformations~\cite{eastman2023spice, ganscha2025qcml, levine2025open}.

\subsection{Hamiltonian Flow Maps} 

While \glspl{MLFF} reduce the cost of each force evaluation with quantum-level accuracy, performing \gls{MD} is still bottlenecked by conventional numerical integration at femtosecond timesteps.
To address this, Hamiltonian flow maps (HFMs)~\cite{ripken2026learning} learn the finite-time evolution in \cref{eq:forward_hamiltonian_map} directly by approximating the flow map $\hmap$ that advances the state $(\pos,\mom)$ over arbitrary timesteps $\t > 0$
\begin{equation}
    \hmap(\pos_t,\mom_t,\t) \coloneqq
    \begin{pmatrix}
        \pos_{t+\t} \\
        \mom_{t+\t}
    \end{pmatrix}.
    \label{eq:hfm-operator}
\end{equation}
Specifically, HFMs are commonly parameterized by the \textit{average phase-space velocity} $\hdisp_\params(\pos_\apos, \mom_\apos, \t)$ over~\mbox{$[\apos,\apos+\t]$}
\begin{equation}
    \hmap_\params(\pos_\apos,\mom_\apos,\t)
    =\begin{pmatrix}\pos_\apos\\\mom_\apos\end{pmatrix}
    +\t\cdot\hdisp_\params(\pos_\apos,\mom_\apos,\t),
    \label{eq:hfm-map}
\end{equation}
and trained to satisfy for all $\t>0$ the condition
\begin{equation}
    \hdisp_\params(\pos_\apos,\mom_\apos,\t) = \frac{1}{\t} \int_{\apos}^{\apos + \t}  \begin{pmatrix}\mom_\tau/\mass\\\force(\pos_\tau)\end{pmatrix}\,\mathrm{d}\tau.
    \label{eq:hfm-map-integral}
\end{equation}
Since Hamilton's equations are autonomous, the Hamiltonian flow depends only on the initial phase-space state $(\pos_\apos,\mom_\apos)$ and the elapsed time $\t > 0$, rather than the absolute time $\apos$, allowing us to drop the subscript $\apos$ below. 

Although \cref{eq:hfm-map-integral} specifies the prediction target, evaluating it would require reference trajectories~\citep{bigi2025flashmd, thiemann2025forcefree}, which shifts the small-timestep bottleneck from inference
to training-data generation. To mitigate this issue, Ref.~\cite{ripken2026learning} derived an integral-free consistency objective
\begin{equation}
    \begin{aligned}
    \mathcal{L}_\mathrm{HFM}(\params, \pos, \force)
    = \mathbb{E}_{\mom,\t} \biggl[ \biggl\| \hdisp_\params(\pos, \mom, \t) - \begin{pmatrix}\mom / \mass \\ \force \end{pmatrix}\\
    - \t \cdot \mathrm{sg}\left[ (\mom / \mass \cdot \partial_{\pos})\hdisp_\params +(\force \cdot \partial_{\mom})\hdisp_\params - \partial_\t \hdisp_\params \right] \biggr\|^2_2 \biggr],
    \end{aligned}
    \label{eq:hfm-loss}
\end{equation}
which essentially bootstraps an \gls{MLFF} to large timesteps. The molecular configurations $\pos$ and force labels $\force$ for training come from existing \gls{MLFF} datasets while the momenta $\mom$ can be sampled efficiently from the Maxwell--Boltzmann distribution, as a per-atom Gaussian. Therefore, training can be performed without access to reference trajectories. Related work has explored trajectory-free learning of Hamiltonian flow maps through the residuals of numerical integration schemes~\cite{fang2025learning}. Concurrent approaches extend trajectory-free learning to stochastic dynamics, incorporating the Langevin thermostat directly into the learned propagator~\cite{mccallum2026langevin,hassan2026kolmogorov}. Here, we scale trajectory-free learning of Hamiltonian flow maps to nearly four million molecular configurations from an existing \gls{MLFF} dataset.

\subsection{Trajectory-free Self-Consistency Objectives} \label{subsec:method-objectives}

The HFM loss in \cref{eq:hfm-loss} imposes two constraints. At $\t=0$, its force component reduces to the force-matching objective in \cref{eq:force-matching-loss}. At $\t>0$, it requires the predicted average phase-space velocity to be consistent with Hamilton's equations. Inspired by the flow map framework from generative modeling~\cite{boffi2025build}, we separate these roles into a {\color{ForceMatching}tangent matching} objective at $\t = 0$ and a finite-time {\color{SelfDistillation}self-consistency} objective at $\t > 0$,
\begin{equation}
    \mathcal{L}(\params,\pos,\force)
    = {\color{ForceMatching}\lambda_{\mathrm{TM}}\mathcal{L}_{\mathrm{TM}}}
    + {\color{SelfDistillation}\lambda_{\mathrm{SD}}\mathcal{L}_{\mathrm{SD}} },
    \label{eq:hfm-training-objective}
\end{equation}
where ${\color{ForceMatching}\lambda_{\mathrm{TM}}}=0.75$ and ${\color{SelfDistillation}\lambda_{\mathrm{SD}}}=0.25$ are loss-specific weights. The tangent matching objective $\mathcal{L}_{\mathrm{TM}}$ is given by
\begin{equation}
    {\color{ForceMatching}\mathcal{L}_{\mathrm{TM}}(\params,\pos,\force)}
    = \mathbb{E}_{\mom}\!\left[
        \left\|
        \hdisp_\params(\pos,\mom,0)
        - \begin{pmatrix}\mom/\mass\\ {\color{ForceMatching}\force}\end{pmatrix}
        \right\|_2^2
    \right].
    \label{eq:tangent-matching}
\end{equation}
Notably, the tangent matching loss anchors the instantaneous dynamics at $\t = 0$, so that the force component of $\hdisp_\params$ can act as a direct-force \gls{MLFF}. To constrain the predictions at $\t > 0$, we propose to use the semi-group property of the Hamiltonian flow. The semi-group property states that a single step of size $\t$ must reach the same positions and momenta as two successive steps of sizes $\s$ and $\t-\s$, for any $0<\s<\t$. Thus, any valid Hamiltonian flow map must satisfy the condition
\begin{equation}
    \Phi(\pos,\mom,\t)
    =
    \Phi(\Phi(\pos,\mom,\s),\t-\s).
    \label{eq:psd-condition}
\end{equation}
This semi-group property can be understood as the deterministic version of the Chapman--Kolmogorov relation. For $\t > 0$, the self-consistency loss in \cref{eq:hfm-loss} can be viewed as a special instance of the semi-group property when the first sub-step becomes infinitesimally small. We will discuss this relation in more detail in \cref{si:consistency}.

For the self-consistency objective $\mathcal{L}_{\mathrm{SD}}$, we therefore use the following loss to encourage the semi-group property,
\begin{equation}
    \begin{aligned}
        {\color{SelfDistillation}{\mathcal{L}_{\mathrm{SD}}}
        (\params,\pos)}
        &= \mathbb{E}_{\mom,\t,\s}
        \biggl[\bigl\| \Phi_\params(\pos, \mom,\t) \\
        &- \operatorname{sg}\!\left[\Phi_\params(\Phi_\params(\pos,\mom,\s),\t-\s)\right]
        \bigr\|_2^2 \biggr],
    \end{aligned}
    \label{eq:psd-training-objective}
\end{equation}
where $\operatorname{sg}[\cdot]$ denotes the stop-gradient operator. In contrast to \cref{eq:hfm-loss}, this consistency loss does not require Jacobian-vector product (JVP) computations, leading to more stable training and compatibility with efficient kernels~\cite{lu2025simplifying}, and access to instantaneous force labels. Therefore, this loss can be evaluated directly on arbitrary molecular geometries, which allows for training on large-scale datasets without \textit{ab-initio} force labels, potentially improving performance. We leave this study for future work.

\subsection{Time-Reversal Consistency} \label{subsec:trc-objective}

One long step and two shorter steps can agree even when both overestimate the amplitude of a molecular vibration. To penalize such errors, we use an additional loss term based on a second property of Hamiltonian dynamics: time reversibility. If the momenta are reversed at the end of a trajectory and the system is propagated for the same duration, it retraces its path and returns to the initial positions with the initial momenta reversed~\cite{frenkel2002understanding}.

Our proposed {\color{SelfDistillation}time-reversal consistency} (TRC) loss reuses the endpoint predicted by the two shorter steps $(\pos', \mom')^\top = \operatorname{sg}\!\left[\Phi_\params(\Phi_\params(\pos,\mom,\s),\t-\s)\right]$ in \cref{eq:psd-training-objective}, and therefore adds only modest computational overhead.
We reverse the momenta at this endpoint and train the UHFM to return in a single step of length $\t$ through
\begin{equation}
    {\color{SelfDistillation}\mathcal{L}_{\mathrm{TRC}}(\params, \pos)}
    = \mathbb{E}_{\mom,\t,\s}\!\left[
        \biggl\|
        \hmap_\params(\pos',-\mom',\t)
        - \begin{pmatrix}\pos\\ -\mom \end{pmatrix}
        \biggr\|_2^2
    \right].
    \label{eq:trc-training-objective}
\end{equation}
Whereas self-distillation uses the predicted endpoint as its target, TRC uses it as the starting point for the return step. The return target depends only on the sampled initial state, even early in training when the predicted endpoint may be inaccurate. We apply TRC for $0<\t\le\t_{\mathrm{TRC}}=20\,\mathrm{fs}$ and backpropagate only through the return step. Combining {\color{ForceMatching}tangent matching}, {\color{SelfDistillation}self-consistency}, and {\color{SelfDistillation}time-reversal consistency} yields our full training objective
\begin{equation}
    \mathcal{L}(\params,\pos,\force)
    = {\color{ForceMatching}\lambda_{\mathrm{TM}}\mathcal{L}_{\mathrm{TM}}}
    + {\color{SelfDistillation}\lambda_{\mathrm{SD}} \left( \mathcal{L}_{\mathrm{SD}} + \mathcal{L}_{\mathrm{TRC}} \right)}.
    \label{eq:hfm-training-objective-with-trc}
\end{equation}
\Cref{si:trc} derives the velocity and force errors used in training and illustrates how TRC penalizes amplitude growth.

\subsection{Training Universal Hamiltonian Flow Maps}

We train our UHFM on the \textsc{SO3LR} dataset~\cite{kabylda2025molecular}, comprising 3,856,645 quantum-mechanical molecular fragments. We use a batch size of up to 128 graphs per GPU and 400 epochs (${\approx}1.57$ million gradient steps) corresponding to a total training time of 36 hours on 8 NVIDIA H200 GPUs. We use the Adam optimizer~\citep{kingma2015adam} with $\beta_1=0.9$ and $\beta_2=0.95$. We linearly warm up the learning rate over the first 1\% of training steps from $\mu_0 = 10^{-6}$ to $\mu_{\text{max}} = 10^{-4}$, followed by a cosine decay to $\mu_{\text{min}} = 10^{-8}$. We clip the global gradient norm to $15$.

Training universal Hamiltonian flow maps requires $(\pos, \force, \mom, \t)$ information in every training step. Existing \gls{MLFF} datasets~\cite{hoja2021qm7, kabylda2025molecular,unke2024biomolecular, eastman2023spice, medrano2024dataset, ganscha2025qcml, levine2025open} give us access to decorrelated molecular geometries $\pos$ and \textit{ab-initio} force labels $\force$. At thermal equilibrium, momenta are independent of the configuration and follow the Maxwell--Boltzmann distribution, allowing them to be sampled at negligible computational overhead as a per-atom Gaussian $\mom \sim \mathcal{N}(\mathbf{0}, k_{\mathrm{B}}T\,\mathbf{M})$, where $\mathbf{M}$ denotes the mass matrix, $k_{\mathrm{B}}$ is the Boltzmann constant, and $T$ is the temperature. Rather than selecting a fixed temperature $T$ for training, we sample $T\sim \mathcal{N}(500\,\mathrm{K}, (150\,\mathrm{K})^2)$, clipped at $T \ge 0$, which allows us to perform simulations across different target temperatures after training. For the consistency objectives, we sample $\t = \tau \cdot \t_{\max}$ with $\tau$ drawn from the mixture $q(\tau) = \sfrac{2}{3}\,\mathcal{B}(1,2) + \sfrac{1}{3}\,\mathcal{U}(0,1)$, where $\mathcal{B}(\cdot, \cdot)$ and $\mathcal{U}(\cdot, \cdot)$ denote the beta and uniform distributions, respectively. This mixture covers all \mbox{$\t \in (0, \t_{\max}]$} while emphasizing smaller timesteps, which helps stabilize training~\cite{ripken2026learning}. Furthermore, we draw the first sub-step for the consistency objectives as $\s = \eta\t$ with $\eta \sim \mathcal{U}(0.3, 0.7)$. We increase the maximum timestep geometrically from $1\,\mathrm{fs}$ to $\t_{\max}=25\,\mathrm{fs}$ over the first $10\%$ of training steps.
We provide implementation details in \cref{si:train}.

\subsection{\texorpdfstring{\scalebox{0.95}{Inference with Universal Hamiltonian Flow Maps}}{Inference with Universal Hamiltonian Flow Maps}}

After training, we can use our UHFM to perform constant energy (NVE) simulations by iteratively applying roll-out steps $\Phi_\params(\pos_t, \mom_t, \t)$ over a finite-time interval $\t \in (0, \t_{\max}]$. To accelerate the \gls{MD} simulation, the step size $\t$ is typically set to $\t=\t_{\max}$, but we can also use smaller, adaptive timesteps, e.g., to resolve transition paths or reactive events, as shown in \cref{sec:sec:temporal-resolution}. 

Our UHFM can also be combined with thermostats and barostats to target other thermodynamic ensembles via symmetric splitting schemes that place a single UHFM step of size $\t$ between two corresponding half-steps of size $\t/2$~\cite{bigi2025flashmd}. In this work, we primarily perform constant temperature (NVT) simulations by combining our UHFM with a Langevin thermostat. In our simulations, we set the characteristic time of the Langevin thermostat to $100\,\mathrm{fs}$, except for Ac-Ala$_{15}$-NMe where we use $500\,\mathrm{fs}$, and apply an \makebox{OBABO} splitting scheme~\cite{bussi2007accurate}. That is, we apply two Ornstein--Uhlenbeck momentum updates with step size $\t/2$ around a single UHFM update with $\t$. 

Finally, we can optionally apply lightweight inference-time filters~\cite{bigi2025flashmd} to prevent flying-ice-cube instabilities~\cite{harvey1998flying} by enforcing the conservation of total linear momentum
\begin{equation}
    \sum_{i=1}^N \mom_{t+\t,i} - \sum_{i=1}^N \mom_{t,i} = 0,
\end{equation}
and the uniform linear motion of the center of mass
\begin{equation}
    \sum_{i=1}^N m_i \pos_{t+\t,i} - \sum_{i=1}^N m_i \pos_{t,i} = \t \sum_{i=1}^N \mom_{t,i}.
\end{equation}
We provide implementation details in \cref{si:sim}. 

\subsection{Model Architecture} 
Our UHFM can be parameterized with any model architecture that follows established inductive biases from contemporary \gls{MLFF} literature, such as radial basis expansions and local atomic neighborhoods~\cite{anstine2024aimnet2, kabylda2025molecular, kovacs2025mace, wood2026family, batatia2026mace, kabylda2026so3lr}. 

In this work, we adopt the Point Edge Transformer (PET) architecture~\citep{pozdnyakov2023smooth}, which is also used by FlashMD~\citep{bigi2025flashmd}. The model combines per-atom embeddings of atomic species and momenta with a charge embedding~\citep{unke2021spookynet}. Pairwise features encode the relative displacement vector and distance between neighboring atoms. Local interactions are computed within a radial cutoff of $r_{\mathrm{cut}} = 4.5\,\text{\AA}$. We use three message-passing layers, each containing two local transformer layers with eight attention heads. The node and edge features have dimensions of 1024 and 256, respectively. To condition the model on the timestep size $\t$, we embed the normalized timestep $\t/\t_{\max}$ using fixed Gaussian random Fourier features~\citep{tancik2020fourier}, pass these features through a two-layer MLP, and add the resulting embedding to the initial features of each atom. We then use two separate output heads to predict the velocity and force contribution to the time-averaged phase-space velocity $\hdisp_\params$ given the current state of the system $(\pos,\mom)$ and the timestep size $\t$ as input. %

The use of relative positions ensures translation invariance. We encourage approximate rotational equivariance via data augmentation during training~\citep{abramson2024alphafold3,plainer2025consistent,ripken2026learning} by applying the same random rotation to the positions, momenta, and force labels of each configuration. During simulation, we can also apply a random rotation to the model inputs $(\pos,\mom)$ at each roll-out step, evaluate the flow map once, and rotate the predicted time-averaged phase-space velocity $\hdisp_\params(\pos,\mom,\t)$ back into the original frame to average out small violations of rotational equivariance~\citep{langer2024probing}.
We provide implementation details in \cref{si:arch}.

\section*{Data, Model and Code availability}
For training, we use the quantum mechanical dataset from SO3LR~\cite{kabylda2025molecular} which was made publicly available by the authors at \url{https://zenodo.org/records/14779793}. We will release our code and model weights upon acceptance at \url{https://github.com/ML4MolSim/hamiltonian-flow-maps}.

\section*{Acknowledgments}
We would like to thank Alin Banka, Tim Ebert, Joshua Futterer, Julia Henkel, Adil Kabylda, Khaled Kahouli, Hartmut Maennel, Johannes Maeß, Martin Michajlow, Johannes Spies, Mark E. Tuckerman and Leon Werner for fruitful discussions and their helpful input.
Computation has been performed on the HPC for Research/Clinic cluster of the Berlin Institute of Health.
WR, GL, ME, KRM, and SC acknowledge support by the German Federal Ministry of Research, Technology and Space (BMFTR) under Grants BIFOLD24B, BIFOLD25B, BIFOLD26B, 01IS18037A, 01IS18025A, and 01IS24087C. MP, and GL are supported by the Konrad Zuse School of Excellence in Learning and Intelligent Systems (\href{https://eliza.school/}{ELIZA}) through the DAAD program Konrad Zuse Schools of Excellence in Artificial Intelligence, sponsored by the Federal Ministry of Education and Research. Further, this work was in part supported by the BMBF under Grants 01IS14013A-E, 01GQ1115, 01GQ0850, 01IS18025A, 031L0207D, and 01IS18037A. KRM was partly supported by the Institute of Information \& Communications Technology Planning \& Evaluation (IITP) grants funded by the Korea government (MSIT) (No.2019-0-00079, Artificial Intelligence Graduate School Program, Korea University, No. 2022-0-00984, Development of Artificial Intelligence Technology for Personalized Plug-and-Play Explanation and Verification of Explanation, and No. RS-2024-00457882, AI Research Hub Project), DFG and HFA. Moreover, we gratefully acknowledge support by the Deutsche Forschungsgemeinschaft (SFB1114, Projects No. A04 and No. B08) and the Berlin Mathematics center MATH+ (AA1-10, AA2-20, and AA-Health). Some of the computing time was made available on the high-performance cluster ``Lise'' at the NHR Center NHR@ZIB. This center is jointly supported by the Federal Ministry of Education and Research and the state governments participating in the NHR (\url{www.nhr-verein.de/unsere-partner}). The authors acknowledge the Charité Berlin University of Medicine High Performance Computing Core Facility (RRID:SCR\_029355) for providing computational resources
that have contributed to the research results reported in this paper. Correspondence to FN, KRM and SC.

\clearpage
\bibliographystyle{unsrtnat}
\bibliography{bibliography}

\clearpage
\onecolumngrid

\appendix
\input{si_style}
\begin{center}
  \large\bfseries
  \makebox[\linewidth][c]{Molecular Dynamics with Universal Hamiltonian Flow Maps Across Chemical Space}\\[2pt]
  (Supplementary Information)
\end{center}
\vspace{1em}
\tableofcontents
\clearpage

\section{Consistency Objectives}
\subsection{Self-Consistency}\label{si:consistency}
Tangent matching fixes the model only at $\t=0$, so the self-distillation losses must carry the force labels to finite steps. We now state three consistency conditions, derive the losses from them, and prove at the end of this section that each of them, together with this zero-timestep anchor, determines the exact flow.
With $\state=(\pos,\mom)$, Hamilton's equations (\cref{eq:hamilton}) read $\dot{\state}=X(\state)$ with the phase-space vector field $X(\state)=(\mom/\mass,\force(\pos))$.
The exact flow map solves
\begin{equation}
  \partial_\t\hmap(\state,\t)=X\bigl(\hmap(\state,\t)\bigr),\qquad \hmap(\state,0)=\state,
  \label{si:consistency:eq:flow}
\end{equation}
and we write it as $\hmap(\state,\t)=\state+\t\,\hdisp(\state,\t)$ with the time-averaged field $\hdisp$ of \cref{eq:hfm-map-integral}.
A model $\hdisp_\params$ defines $\hmap_\params(\state,\t)=\state+\t\,\hdisp_\params(\state,\t)$, which leaves the state unchanged at $\t=0$ by construction, and tangent matching (\cref{eq:tangent-matching}) imposes the anchor
\begin{equation}
  \hdisp_\params(\state,0)=X(\state)
  \label{si:consistency:eq:anchor}
\end{equation}
at the training configurations.
The characterization follows \citet{boffi2025flow,boffi2025build}, who stated it for the two-time flow maps of generative models. For a time-independent Hamiltonian the map depends only on $\t$, which shortens the statements.

\begin{figure}[t]
\centering
\resizebox{\linewidth}{!}{%
\begin{tikzpicture}[
    font=\footnotesize,
    declare function={traj(\x)=0.6*sin(55*\x+40);},
    traj/.style={GreySoft!60, line width=1.1pt, -{Stealth[length=5.5pt,width=4.4pt]}},
    mid/.style={postaction={decorate}, decoration={markings,
      mark=at position #1 with {\arrow{Stealth[length=4.6pt,width=3.8pt]}}}},
    jump/.style={SelfDistillation, line width=0.9pt, mid=0.56},
    part/.style={SelfDistillation!45, line width=0.9pt, mid=0.6},
    field/.style={ForceMatching, line width=1.3pt, -{Stealth[length=4.2pt,width=3.6pt]}},
    dot/.style={circle, fill=black, inner sep=0pt, minimum size=3.6pt},
    lbl/.style={inner sep=0pt},
    mol/.style={inner sep=0pt},
  ]
  \def\siconsTraj{\draw[traj] plot[domain=0.1:5.5, samples=80, smooth] (\x,{traj(\x)});}
  \def\siconsCommon{%
    \draw[jump] (z) to[bend left=70] (e);
    \node[lbl] at (2.41,1.53) {$\t$};
    \node[dot] at (z) {}; \node[dot] at (e) {};
    \node[lbl] at (0.60,0.86) {$\state_\apos$};
    \node[lbl] at (5.35,-0.77) {$\state_{\apos+\t}$};
    \node[mol] at (0.62,1.65) {\includegraphics[width=1.55cm]{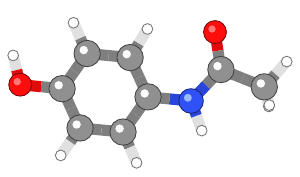}};
    \node[mol] at (5.0,-1.72) {\includegraphics[width=1.5cm]{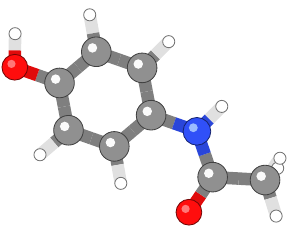}};}
  \begin{scope}
    \siconsTraj
    \coordinate (z) at (0.9,{traj(0.9)}); \coordinate (m) at (2.9,{traj(2.9)}); \coordinate (e) at (4.9,{traj(4.9)});
    \draw[part] (z) to[bend left=34] (m);
    \draw[part] (m) to[bend left=30] (e);
    \node[lbl] at (2.16,0.85) {$\s$};
    \node[lbl] at (3.77,0.25) {$\t-\s$};
    \node[dot] at (m) {};
    \node[lbl] at (2.66,-0.60) {$\state_{\apos+\s}$};
    \node[mol] at (2.55,-1.42) {\includegraphics[width=1.5cm]{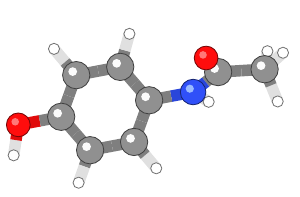}};
    \siconsCommon
    \node[anchor=west] at (-0.15,2.7) {\textbf{a}\enspace Semigroup (PSD)};
  \end{scope}
  \begin{scope}[xshift=5.95cm]
    \siconsTraj
    \coordinate (z) at (0.9,{traj(0.9)}); \coordinate (s) at (1.6,{traj(1.6)}); \coordinate (e) at (4.9,{traj(4.9)});
    \draw[part] (s) to[bend left=30] (e);
    \draw[field] plot[domain=0.9:1.6, samples=12] (\x,{traj(\x)});
    \node[lbl] at (2.71,0.86) {$\t-\delta t$};
    \node[lbl, text=ForceMatching] at (1.18,0.27) {$X$};
    \node[dot] at (s) {};
    \siconsCommon
    \node[anchor=west] at (-0.15,2.7) {\textbf{b}\enspace Eulerian (ESD)};
  \end{scope}
  \begin{scope}[xshift=11.9cm]
    \siconsTraj
    \coordinate (z) at (0.9,{traj(0.9)}); \coordinate (m) at (4.2,{traj(4.2)}); \coordinate (e) at (4.9,{traj(4.9)});
    \draw[part] (z) to[bend left=30] (m);
    \draw[field] plot[domain=4.2:4.9, samples=12] (\x,{traj(\x)});
    \node[lbl] at (2.70,0.89) {$\t-\delta t$};
    \node[lbl, text=ForceMatching] at (4.61,-0.86) {$X$};
    \node[dot] at (m) {};
    \siconsCommon
    \node[anchor=west] at (-0.15,2.7) {\textbf{c}\enspace Lagrangian (LSD)};
  \end{scope}
\end{tikzpicture}%
}
\caption{Three characterizations of the exact flow map.
Gray, an exact trajectory in phase space, with configurations at the marked states $\state=(\pos,\mom)$.
Each panel compares one step of length $\t$ (dark purple) with a two-part route that must end at the same state.
Its parts are shorter steps (light purple) and, in \textbf{b} and \textbf{c}, a short move of duration $\delta t$ under the exact Hamiltonian dynamics $\dot{\state}=X(\state)$ (blue).
\textbf{a}~Semigroup: steps of $\s$ and $\t-\s$.
\textbf{b}~Eulerian: a move along $X$ at the start, then a step of $\t-\delta t$.
\textbf{c}~Lagrangian: a step of $\t-\delta t$, then a move along $X$ at the endpoint.
As $\delta t\to0$, the blue move points along $X$, taken at the start in \textbf{b} and at the endpoint in \textbf{c}, and the two routes become the differential conditions (E) and (L).}
\label{si:consistency:fig:conditions}
\end{figure}

\textbf{Characterizations of the exact flow map.}
Each condition compares one large step of length $\t$ with a combination of two smaller parts that must end at the same state (\cref{si:consistency:fig:conditions}).

\emph{Semigroup (P).}
One step must agree with any two shorter steps that cover the same time (\cref{eq:psd-condition}):
\begin{equation}
  \hmap_\params(\state,\t)=\hmap_\params\bigl(\hmap_\params(\state,\s),\t-\s\bigr)\quad\text{for all } 0<\s<\t. \tag{P}
\end{equation}

\emph{Eulerian (E).}
In the limit where the first sub-step becomes infinitesimally short, the system advances along its true instantaneous velocities and forces, and the model covers the remaining interval:
\begin{equation}
  \partial_\t\hmap_\params(\state,\t)=\bigl(X(\state)\cdot\partial_\state\bigr)\,\hmap_\params(\state,\t), \tag{E}
\end{equation}
where $X\cdot\partial_\state=(\mom/\mass)\cdot\partial_\pos+\force\cdot\partial_\mom$ differentiates along the vector field.
This is the condition behind the HFM loss in \cref{eq:hfm-loss}.

\emph{Lagrangian (L).}
In the limit where the final sub-step becomes infinitesimally short, the model covers the interval first, followed by a step along the endpoint velocities and forces provided by the model at $\t=0$:
\begin{equation}
  \partial_\t\hmap_\params(\state,\t)=\hdisp_\params\bigl(\hmap_\params(\state,\t),0\bigr). \tag{L}
\end{equation}

If the anchor holds everywhere and the model is sufficiently smooth, any one of these conditions is enough to make it the exact flow map.

\textbf{Losses.}
Substituting $\hmap_\params=\state+\t\,\hdisp_\params$ gives the following targets, and we penalize the squared difference between the two sides with the target side under a stop-gradient $\mathrm{sg}$:
\begin{alignat}{2}
  &\text{ESD:}\quad && \hdisp_\params(\state,\t)=\mathrm{sg}\Bigl[X(\state)+\t\,\bigl((X(\state)\cdot\partial_\state)-\partial_\t\bigr)\hdisp_\params(\state,\t)\Bigr],
  \label{si:consistency:eq:esd}\\
  &\text{LSD:}\quad && \hdisp_\params(\state,\t)+\t\,\partial_\t\hdisp_\params(\state,\t)=\mathrm{sg}\Bigl[\hdisp_\params\bigl(\hmap_\params(\state,\t),0\bigr)\Bigr],
  \label{si:consistency:eq:lsd}\\
  &\text{PSD:}\quad && \hdisp_\params(\state,\t)=\mathrm{sg}\Bigl[\eta\,\hdisp_{\params}(\state,\s)+(1-\eta)\,\hdisp_{\params}(\tilde{\state},\t-\s)\Bigr],\qquad \tilde{\state}=\hmap_{\params}(\state,\s).
  \label{si:consistency:eq:psd}
\end{alignat}
For ESD, the product rule turns (E) into $\hdisp_\params+\t\,\partial_\t\hdisp_\params=X+\t\,(X\cdot\partial_\state)\hdisp_\params$, which is rearranged in \cref{si:consistency:eq:esd} and is the forward-time counterpart of the MeanFlow identity~\cite{geng2025mean}.
Where self-distillation for generative models uses the model's own zero-timestep field for $X$~\cite{boffi2025build}, ESD uses the sampled momenta and the force label. At $\t=0$, we use the tangent-matching residual in \cref{eq:tangent-matching} directly.
For LSD, the product rule gives the left side of (L) directly. Because the endpoint carries no label, the model's zero-timestep prediction there replaces the true field $X$.
The ESD loss is \cref{eq:hfm-loss}.
For PSD, we follow Ref.~\cite{boffi2025build} and omit a factor of $\t^2$ that arises when expressing \cref{eq:psd-training-objective} in terms of $\hdisp_\params$. With $\eta=\s/\t$, this yields \cref{si:consistency:eq:psd}.\looseness-1

In practice, we additionally correct both shorter PSD steps to conserve linear and angular momentum and maintain constant center-of-mass velocity (\cref{si:train}). These corrections leave the exact Hamiltonian dynamics of the isolated systems considered here unchanged.

\textbf{What each loss requires.}
The losses differ in whether they need derivatives of the network with respect to its inputs or evaluations at states the network generated itself.
ESD evaluates the model only at the training configuration, where the force label is known, but its target requires a Jacobian--vector product of $\hdisp_\params$ along $(X,-1)$ in $(\state,\t)$, that is, forward-mode differentiation through the whole network.
LSD needs both, a derivative with respect to $\t$ and a second evaluation at the propagated endpoint, and its gradient passes through $\partial_\t\hdisp_\params$, a mixed second derivative.
PSD needs no derivative with respect to the inputs. Its target consists of two forward passes without gradient, one of them at the intermediate state, so it works with any kernel that supports back-propagation, including fused attention kernels without forward-mode derivatives~\cite{lu2025simplifying}.
The price of LSD and PSD is that generated states can lie off the training distribution and need their neighbor graphs rebuilt at the moved positions.
With the stop-gradient, exact solutions remain fixed points of training, but an imperfect model need not minimize the full residual, and the proposition below says nothing about states that the losses never sample.

For imperfect models the conditions differ in what they detect. PSD alone, for instance, cannot see a uniform exponential growth of amplitude (\cref{si:trc}).

\textbf{Formal statement and proof.}
Let $D$ be an open region of phase space on which $\potential$ is twice continuously differentiable, so that $X$ is locally Lipschitz, and such that every exact trajectory starting in $D$ exists and remains in $D$ for $0\le\t\le\t_{\max}$ (if $\potential$ is twice continuously differentiable on all of configuration space and bounded from below, every energy sublevel set $\{\hamiltonian<E\}$ is such a region).
Let $\hdisp_\params$ be continuous on $D\times[0,\t_{\max}]$ and continuously differentiable on $D\times(0,\t_{\max}]$, let it satisfy the anchor on all of $D$, and let $\hmap_\params$ map into $D$.

\textbf{Proposition.}
Under these assumptions, $\hmap_\params=\hmap$ on $D\times[0,\t_{\max}]$ if and only if one of the conditions (P), (E) or (L) holds for all $\state\in D$ and $0<\t\le\t_{\max}$.

\textit{Proof.}
The exact flow satisfies all three conditions.
It is continuously differentiable because $X$ is~\cite{hairer1993solving}, and its field $\hdisp(\state,\t)=\t^{-1}\!\int_0^{\t}X(\hmap(\state,\tau))\,\mathrm{d}\tau$ is continuous with $\hdisp(\state,0)=X(\state)$.
(L) is \cref{si:consistency:eq:flow} with the anchor inserted.
(P) holds because $\tau\mapsto\hmap(\hmap(\state,\s),\tau)$ and $\tau\mapsto\hmap(\state,\s+\tau)$ solve \cref{si:consistency:eq:flow} from the same state, and differentiating (P) with respect to $\s$ at $\s=0$ gives (E).

Conversely, with the anchor, (L) states that $\t\mapsto\hmap_\params(\state,\t)$ solves \cref{si:consistency:eq:flow} with initial value $\state$, and for locally Lipschitz $X$ this solution is unique~\cite{hairer1993solving}.
For (E), fix $\state$ and $T\le\t_{\max}$ and follow the exact trajectory $\state_\tau=\hmap(\state,\tau)$.
By the chain rule and (E),
\begin{equation}
  \frac{\mathrm{d}}{\mathrm{d}\tau}\,\hmap_\params(\state_\tau,T-\tau)
  =\bigl[(X(\state_\tau)\cdot\partial_\state)-\partial_\t\bigr]\hmap_\params(\state_\tau,T-\tau)=0
  \qquad\text{for } 0\le\tau<T,
\end{equation}
so $\hmap_\params(\state_\tau,T-\tau)$ is constant for $\tau<T$, and continuity gives $\hmap_\params(\state,T)=\lim_{\tau\uparrow T}\hmap_\params(\state_\tau,T-\tau)=\hmap_\params(\state_T,0)=\state_T$.
This is the sufficiency proof of \citet{ripken2026learning} written for the map, and because it uses $X$ only along the exact trajectory, it holds without the anchor and without $\hmap_\params$ mapping into $D$.
For (P), splitting $\t$ into $\t-\epsilon$ and a short second step $\epsilon$ gives
\begin{equation}
  \frac{\hmap_\params(\state,\t)-\hmap_\params(\state,\t-\epsilon)}{\epsilon}
  =\hdisp_\params\bigl(\hmap_\params(\state,\t-\epsilon),\epsilon\bigr)
  \xrightarrow{\;\epsilon\to0^+\;}X\bigl(\hmap_\params(\state,\t)\bigr)
  \qquad\text{for } 0<\t\le\t_{\max}
\end{equation}
by joint continuity of $\hdisp_\params$ and the anchor. For $\t<\t_{\max}$, splitting $\t+\epsilon$ into $\t$ and $\epsilon$ gives the same forward limit.
At $\t=0$, the parameterization gives $\partial_\t^+\hmap_\params(\state,0)=\hdisp_\params(\state,0)=X(\state)$, so (L) holds and the first case applies.

The proof shows where the anchor enters.
In (L), the model's zero-timestep field $X_\params=\hdisp_\params(\cdot,0)$ appears explicitly at the predicted endpoint. In (P), it emerges in the limit of an infinitesimally short final substep.
Without the anchor, both conditions make $\hmap_\params$ the exact flow of $X_\params$ (for locally Lipschitz $X_\params$), which inherits the force error of $X_\params$ but adds no integration error.
The anchor must therefore hold wherever the steps lead, whereas tangent matching imposes it only at the training configurations.
(P) also needs $\hdisp_\params$ itself, rather than only $\hmap_\params$, to be continuous at $\t=0$, since this is what identifies the generator of the semigroup with the anchored field $X$. The flow of any other vector field, used for $\t>0$, gives a continuous $\hmap_\params$ that satisfies (P) and the anchor, but its $\hdisp_\params$ jumps at $\t=0$.
(E), in contrast, involves $X$ itself, and only at the initial state.

\subsection{Time-Reversal Consistency}\label{si:trc}

The molecular Hamiltonian is even in the momenta, $\hamiltonian(\pos,-\mom)=\hamiltonian(\pos,\mom)$. Thus, if $(\pos(t),\mom(t))$ solves Hamilton's equations, so does $(\pos(\t-t),-\mom(\t-t))$~\cite{hairer2006geometricbook}. Writing $S(\pos,\mom)=(\pos,-\mom)$, we obtain
\begin{equation}
    \state'=\hmap(\state,\t)
    \qquad\Longrightarrow\qquad
    \hmap(S\state',\t)=S\state .
    \label{si:trc:eq:reversibility}
\end{equation}
Reversing the momenta at the end of a step and propagating for the same time thus recovers the initial positions with reversed momenta.

For the predicted endpoint $\state'=(\pos',\mom')=\operatorname{sg}\!\left[\Phi_\params(\Phi_\params(\pos,\mom,\s),\t-\s)\right]$, the return step from $S\state'$ to $S\state$ must reverse the displacement, whereas the change in momentum is the same as in the forward step, since $(-\mom)-(-\mom')=\mom'-\mom$. The forward averages
\begin{equation}
    \mvel_{\rightarrow}=\frac{\pos'-\pos}{\t},
    \qquad
    \mforce_{\rightarrow}=\frac{\mom'-\mom}{\t}
\end{equation}
therefore give the return targets $(-\mvel_{\rightarrow},\mforce_{\rightarrow})$. Rather than penalizing the raw state error in \cref{eq:trc-training-objective}, we divide each component by $\t$ before squaring and weight the velocity errors by atomic mass. For the return predictions $(\mvel_{\leftarrow},\mforce_{\leftarrow})=\hdisp_\params(S\state',\t)$, this gives the per-molecule errors
\begin{equation}
    \ell^{\vel}_{\mathrm{TRC}}=\frac{1}{3N}\sum_{i=1}^{N}m_i
        \bigl\|\mvel_{\leftarrow,i}+\mvel_{\rightarrow,i}\bigr\|^2,
    \qquad
    \ell^{\force}_{\mathrm{TRC}}=\frac{1}{3N}\sum_{i=1}^{N}
        \bigl\|\mforce_{\leftarrow,i}-\mforce_{\rightarrow,i}\bigr\|^2 .
    \label{si:trc:eq:loss}
\end{equation}
Here $N$ is the number of atoms and $m_i$ is the mass of atom $i$. We apply the robust weighting in \cref{si:train:eq:objective} separately to each term.

\begin{figure}[!htbp]
    \centering
    \includegraphics[width=\linewidth]{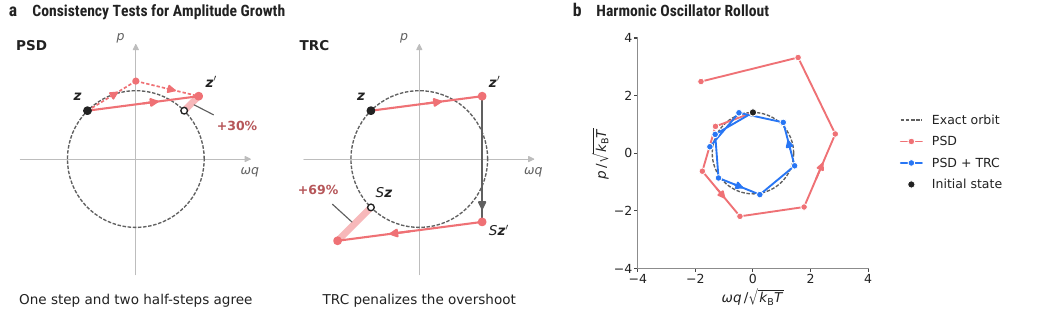}
    \caption{Time-reversal consistency suppresses amplitude growth in a harmonic oscillator.
    \textbf{(a)}~One full step and two half-steps agree despite a $30\%$ amplitude error. The pink segments show the amplitude errors after the forward step ($+30\%$) and the round trip ($+69\%$). Open circles mark the exact forward and return targets.
    \textbf{(b)}~Over successive $7.5\,\mathrm{fs}$ steps, the model trained with PSD alone (red) drifts away from the exact orbit (dashed), whereas the model trained with PSD and TRC (blue) stays close to it. Both start at the black dot. In this experiment, TRC reverses a single model step rather than the two shorter steps used in UHFM training.}
    \label{si:trc:fig:toy}
\end{figure}

\textbf{Amplitude growth in a harmonic oscillator.}
We observed that models trained with tangent matching and progressive self-distillation (PSD) could remain stable at long timesteps yet break bonds at shorter ones as errors accumulated in fast vibrations. To isolate this effect, we consider a harmonic oscillator with a period of $9\,\mathrm{fs}$, representative of an O--H stretch. In the scaled phase space of \cref{si:trc:fig:toy}, the distance from the origin is the oscillation amplitude.

Suppose a model predicts the phase correctly but multiplies the amplitude by $1.30$ over one step and by $\sqrt{1.30}$ over each half-step. Both predictions reach the same point outside the exact orbit, so the PSD error for this split is zero. This agreement at a particular timestep and split is weaker than the conditions in \cref{si:consistency}, which require exact tangent matching and consistency across all states and intervals.

Reversing the momentum leaves the amplitude unchanged. If the same error recurs on the return step, an initial amplitude of $1$ grows to $1.30^2=1.69$ instead of returning to $1$ (\figpanel{si:trc:fig:toy}{a}). TRC penalizes this discrepancy. Reversibility alone does not determine the correct dynamics since even the identity map satisfies \cref{si:trc:eq:reversibility}. We therefore use TRC alongside tangent matching and PSD. In the corresponding numerical experiment, adding TRC substantially reduces the amplitude drift observed over successive $7.5\,\mathrm{fs}$ steps (\figpanel{si:trc:fig:toy}{b}).

\section{Implementation Details}

\subsection{Model Architecture}\label{si:arch}
We adapt the Point-Edge Transformer (PET)~\cite{pozdnyakov2023smooth}, with the hyperparameters of the released universal FlashMD models~\cite{bigi2025flashmd}, to predict finite-time phase-space updates (\cref{si:arch:tab:hyper}).
Following \citet{ripken2026learning}, we write $\hmap_\params(\state,\t)=\state+\t\,(\mvel,\mforce)$, where $\state=(\pos,\mom)$, and predict the mean fields from positions $\pos$, momenta $\mom$, atomic numbers $Z$, total charge $Q$ and timestep $\t$.
Conditioning on a continuous timestep allows evaluating the network at $\t=0$ for tangent matching and at the PSD sub-steps $\eta\t$ and $(1-\eta)\t$.

For $\t>0$, the mean forces $\mforce$ are averaged along a momentum-dependent trajectory (\cref{eq:hfm-map-integral}). The training target therefore does not constitute a conservative field of the initial positions anymore, as it is the case for \glspl{MLFF}~\cite{bigi2025dark}.
We therefore read out Cartesian vectors from final center features $h_i$ and directed-pair messages $m_{ij}$,
\begin{equation}
    \boldsymbol y_i =
    g^{\mathrm{node}}_{\boldsymbol y}(h_i)
    + \sum_{j\in\mathcal N(i)} f_{\mathrm{cut}}(r_{ij})\,
      g^{\mathrm{pair}}_{\boldsymbol y}(m_{ij}),
    \qquad \boldsymbol y\in\{\mvel,\mforce\}.
    \label{si:arch:eq:readout}
\end{equation}
Here $f_{\mathrm{cut}}(r_{ij})$ is the cosine cutoff factor. Each independent MLP $g$ outputs Cartesian components rather than scalar weights on bond directions.
The node term can represent $\mvel_i=\mom_i/m_i$ even for an isolated atom, where any pair-only sum vanishes.
Masses are not given as inputs, which requires the network to learn standard elemental inverse masses from species. With this, the network cannot distinguish isotope masses at fixed $Z$.

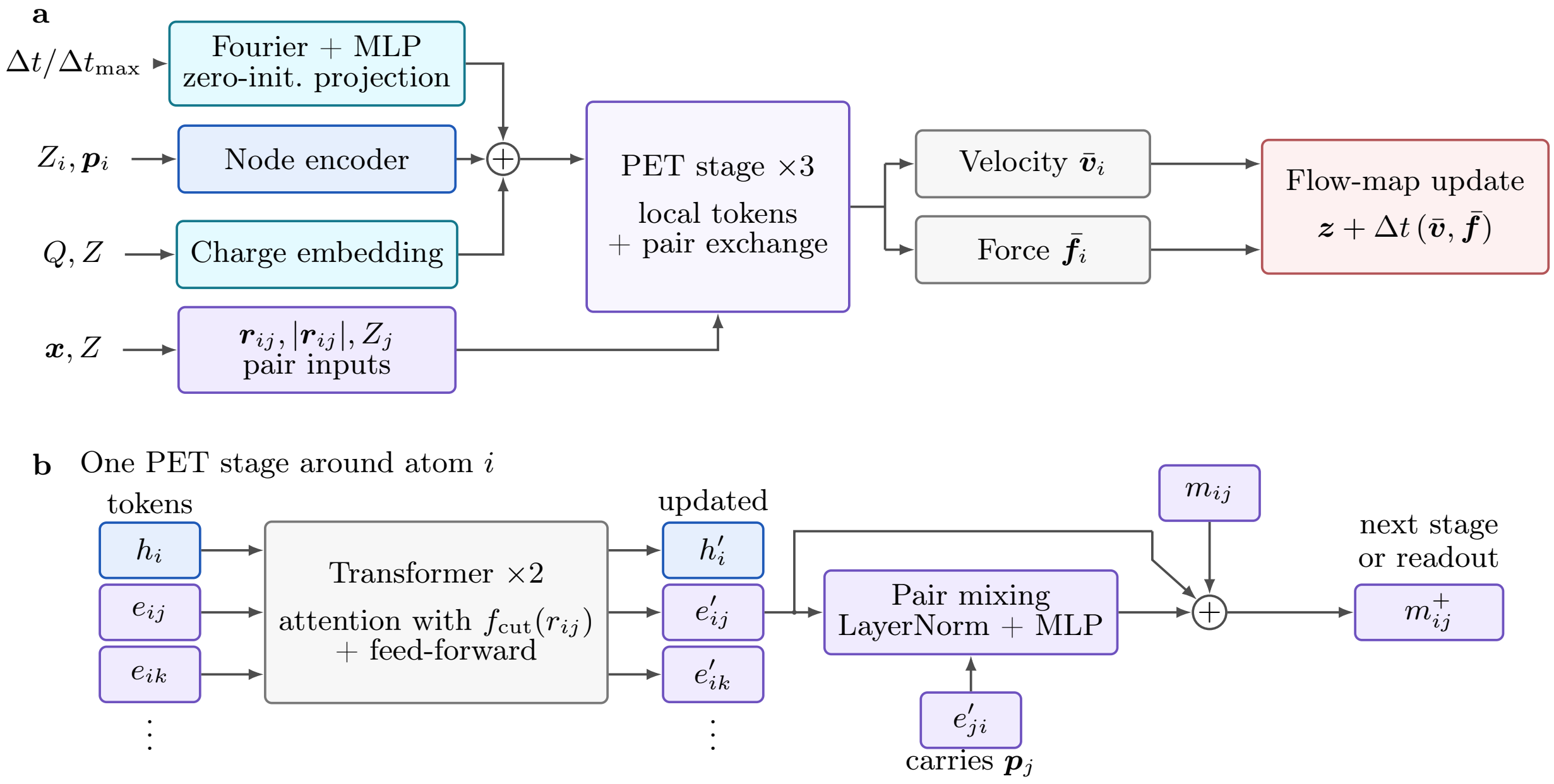
\begin{figure}[t]
    \centering
    \begin{tikzpicture}[
    x=1cm, y=1cm, font=\small,
    block/.style={draw=GreySoft, line width=0.7pt, rounded corners=2pt,
        align=center, inner sep=4pt, minimum height=0.70cm},
    flow/.style={-{Latex[length=1.6mm]}, line width=0.7pt, draw=black!70},
    wire/.style={line width=0.7pt, draw=black!70},
    nodeblock/.style={block, draw=BlueIntense!75!black, fill=BlueSoft!22},
    pairblock/.style={block, draw=PurpleIntense!75!black, fill=PurpleSoft!25},
    condblock/.style={block, draw=CyanIntense!55!black, fill=CyanSoft!25},
    token/.style={block, minimum width=1.05cm, minimum height=0.58cm,
        inner sep=2pt},
    note/.style={font=\footnotesize, align=center}
]
    \node[anchor=west, font=\small\bfseries] at (-0.05,2.05) {a};
    \node (tinput) at (0.50,1.55) {$\t/\t_{\max}$};
    \node (ninput) at (0.50,0.55) {$Z_i,\mom_i$};
    \node (pinput) at (0.50,-1.45) {$\pos,Z$};
    \node (qinput) at (0.50,-0.45) {$Q,Z$};

    \node[condblock, minimum width=2.90cm] (time) at (3.05,1.55)
        {Fourier + MLP\\[-1pt]\footnotesize zero-init.\ projection};
    \node[nodeblock, minimum width=2.90cm] (encoder) at (3.05,0.55)
        {Node encoder};
    \node[pairblock, minimum width=2.90cm] (pairs) at (3.05,-1.45)
        {$\boldsymbol r_{ij},|\boldsymbol r_{ij}|,Z_j$\\[-1pt]\footnotesize pair inputs};
    \node[condblock, minimum width=2.90cm] (charge) at (3.05,-0.45)
        {Charge embedding};
    \foreach \source/\target in {tinput/time,ninput/encoder,pinput/pairs,qinput/charge}
        \draw[flow,shorten <=1mm] (\source.east) -- (\target.west);

    \node[circle, draw=black!70, line width=0.7pt,
        minimum size=0.30cm, inner sep=0pt, font=\footnotesize]
        (addtime) at (5.00,0.55) {$+$};
    \draw[flow] (encoder.east) -- (addtime.west);
    \draw[flow] (time.east) -| (addtime.north);

    \node[block, draw=PurpleIntense!75!black, fill=PurpleSoft!12,
        minimum width=2.75cm, minimum height=2.20cm] (pet) at (7.25,0.05)
        {PET stage $\times3$\\[4pt]\footnotesize local tokens\\[-1pt]
         \footnotesize + pair exchange};
    \draw[flow] (addtime.east) -- (pet.west |- addtime.east);
    \draw[flow] (charge.east) -| (addtime.south);
    \draw[flow] (pairs.east) -| (pet.south);

    \node[block, fill=GreySoft!6, minimum width=2.45cm] (velocity) at (10.55,0.50)
        {Velocity $\mvel_i$};
    \node[block, fill=GreySoft!6, minimum width=2.45cm] (force) at (10.55,-0.40)
        {Force $\mforce_i$};
    \draw[wire] (pet.east) -- (9.00,0.05);
    \draw[wire] (9.00,0.50) -- (9.00,-0.40);
    \foreach \target in {velocity,force}
        \draw[flow] (9.00,0 |- \target.west) -- (\target.west);

    \node[block, draw=RedIntense!75!black, fill=RedSoft!20,
        minimum width=3.00cm, minimum height=1.40cm] (update) at (14.45,0.05)
        {Flow-map update\\[4pt]$\state+\t\,(\mvel,\mforce)$};
    \draw[flow] (velocity.east) -- (update.west |- velocity.east);
    \draw[flow] (force.east) -- (update.west |- force.east);

    \begin{scope}[yshift=-0.4cm]
    \node[anchor=west, font=\small\bfseries] at (-0.05,-2.25) {b};
    \node[anchor=west] at (0.45,-2.25) {One PET stage around atom $i$};
    \node[note] at (1.30,-2.65) {tokens};
    \node[note] at (7.20,-2.65) {updated};

    \node[token, draw=BlueIntense!75!black, fill=BlueSoft!22]
        (hi) at (1.30,-3.15) {$h_i$};
    \node[token, draw=PurpleIntense!75!black, fill=PurpleSoft!25]
        (eij) at (1.30,-3.80) {$e_{ij}$};
    \node[token, draw=PurpleIntense!75!black, fill=PurpleSoft!25]
        (eik) at (1.30,-4.45) {$e_{ik}$};
    \node[note] at (1.30,-4.98) {$\vdots$};

    \node[block, minimum width=3.00cm, minimum height=1.90cm,
        fill=GreySoft!6] (transformer) at (4.30,-3.80)
        {Transformer $\times2$\\[4pt]\footnotesize attention with $f_{\mathrm{cut}}(r_{ij})$\\[-1pt]
         \footnotesize + feed-forward};
    \foreach \source in {hi,eij,eik}
        \draw[flow] (\source.east) -- (transformer.west |- \source.east);

    \node[token, draw=BlueIntense!75!black, fill=BlueSoft!22]
        (hout) at (7.20,-3.15) {$h_i'$};
    \node[token, draw=PurpleIntense!75!black, fill=PurpleSoft!25]
        (eout) at (7.20,-3.80) {$e_{ij}'$};
    \node[token, draw=PurpleIntense!75!black, fill=PurpleSoft!25]
        (ekout) at (7.20,-4.45) {$e_{ik}'$};
    \node[note] at (7.20,-4.98) {$\vdots$};
    \foreach \target in {hout,eout,ekout}
        \draw[flow] (transformer.east |- \target.west) -- (\target.west);

    \node[pairblock, minimum width=2.55cm, minimum height=0.80cm]
        (exchange) at (9.90,-3.80)
        {Pair mixing\\[-1pt]\footnotesize LayerNorm + MLP};
    \draw[flow] (eout.east) -- (exchange.west);
    \node[token, draw=PurpleIntense!75!black, fill=PurpleSoft!25]
        (reverse) at (9.90,-4.93) {$e_{ji}'$};
    \node[note] at (9.90,-5.38) {carries $\mom_j$};
    \draw[flow] (reverse.north) -- (exchange.south);
    \node[circle, draw=black!70, line width=0.7pt,
        minimum size=0.35cm, inner sep=0pt, font=\small]
        (addmessage) at (12.40,-3.80) {$+$};
    \draw[flow] (exchange.east) -- (addmessage.west);
    \draw[wire] (8.05,-3.80) -- (8.05,-2.95) -- (11.80,-2.95);
    \draw[flow] (11.80,-2.95) -- (11.80,-3.25) -- (addmessage.135);
    \fill[black!70] (8.05,-3.80) circle[radius=0.7pt];
    \node[token, draw=PurpleIntense!75!black, fill=PurpleSoft!25]
        (oldmessage) at (12.40,-2.55) {$m_{ij}$};
    \draw[flow] (oldmessage.south) -- (addmessage.north);
    \node[token, minimum width=1.55cm,
        draw=PurpleIntense!75!black, fill=PurpleSoft!25]
        (message) at (14.70,-3.80) {$m_{ij}^{+}$};
    \draw[flow] (addmessage.east) -- (message.west);
    \node[note] at (14.70,-3.05) {next stage\\or readout};
    \end{scope}
\end{tikzpicture}%
    \caption{PET~\cite{pozdnyakov2023smooth} combines local attention and directed-pair message passing to predict a timestep-conditioned phase-space update. See~\cref{si:arch:tab:hyper} for hyperparameter details.
    \textbf{a}~Input features and outputs of the PET model.
    Both output heads read center features and final pair messages.
    \textbf{b}~Center token $h_i$ (blue) and neighbor tokens $e_{ij}$ (purple) are processed jointly.
    The reverse token $e_{ji}'$ carries information from atom $j$, including its momentum.
    The sum combines the old message, the local updated token and the mixed forward/reverse tokens, as in \cref{si:arch:eq:exchange}.
    Pair encoders, channel projections and other pairs' exchange paths are omitted.
    }
    \label{si:arch:fig:pet}
\end{figure}

To combine momentum with local chemistry, the node encoder linearly compresses a species embedding concatenated with a momentum MLP (\figpanel{si:arch:fig:pet}{a}).
Each PET stage forms pair tokens $e_{ij}$ from $\boldsymbol r_{ij}=\pos_j-\pos_i$, its length, the neighbor species and the carried message $m_{ij}$.
The transformer blocks use pre-normalization with RMSNorm~\cite{zhang2019root} and contract center features to the pair width for joint attention within each center-plus-neighbors token set.
Cosine switching multiplies neighbors' unnormalized attention weights and their readout contributions, smoothly removing interactions at the cutoff.
Updated tokens $e_{ij}'$ are exchanged between centers according to
\begin{equation}
    m_{ij}^{+}=m_{ij}+e_{ij}'
    +B\!\left(\mathrm{LN}\!\left([e_{ij}',e_{ji}']\right)\right),
    \label{si:arch:eq:exchange}
\end{equation}
where $B$ is an MLP and $\mathrm{LN}$ is LayerNorm.
Momenta enter only the center features, so the relative velocity of neighboring atoms $i$ and $j$, which controls how their separation changes, becomes accessible to their pair message only after the first exchange (\figpanel{si:arch:fig:pet}{b}).

Three stages with a final exchange give center features three-hop and pair messages four-hop geometric receptive fields ($4r_c=18\,\text{\AA}$ for the parameters in \cref{si:arch:tab:hyper}), while attention within each atom's neighborhood keeps cost linear in atom count at fixed neighbor capacity.

Training starts from a timestep-independent mean field by adding a time embedding with a zero-initialized final projection to the initial node features.
The embedding uses a SiLU MLP on frozen Gaussian Fourier features~\cite{tancik2020fourier} of $\t/\t_{\max}$, where $\t_{\max}$ is the final training-range limit.

A SpookyNet-style total-charge embedding~\cite{unke2021spookynet}, added once to the initial node features, lets the model train on SO3LR's charged structures and vanishes for the neutral molecules simulated here.

The architecture builds in translation invariance and permutation equivariance without imposing symplecticity. We use rotation augmentation~\cite{abramson2024alphafold3} during training (\cref{si:train}) to learn approximate rotational equivariance and during inference (\cref{si:sim}) to average out the remaining equivariance errors, and a time-reversal consistency loss (\cref{si:trc}) for learning time reversibility.

\begin{table}[t]
    \centering
    \caption{PET settings and parameter count, including the charge embedding.
    The momentum encoder alone contributes $21.0$ million parameters ($28\%$ of the total).
    Profiled SO3LR graphs averaged $14.6$ neighbors per atom.}
    \label{si:arch:tab:hyper}
    \small
    \begin{tabular}{@{}ll@{}}
        \toprule
        Quantity & Setting \\
        \midrule
        PET stages; transformer blocks per stage & $3$; $2$ \\
        Center / pair width & $1024$ / $256$ \\
        Attention heads; gated pair / center width & $8$; $512$ / $2048$ \\
        Momentum MLP (SiLU hidden layers) & $3\to4096\to4096\to1024$ \\
        Readout MLPs & Two SiLU hidden layers of width $256$ \\
        Cutoff; cosine switching width & $4.5\,\text{\AA}$; $0.2\,\text{\AA}$ \\
        Neighbor capacity & $64$ (Maximum in dataset: $61$) \\
        Fourier embedding & $256$ frozen $\mathcal N(0,1)$ frequencies; $512$ features \\
        Additive time MLP & $512\to1024\to1024$, zero-initialized output \\
        Parameters & $74.8$ M \\
        \bottomrule
    \end{tabular}
\end{table}

\subsection{Training}\label{si:train}
We optimize the objective of \cref{eq:hfm-training-objective} with progressive self-distillation (PSD, \cref{eq:psd-training-objective}) as the self-distillation term, complemented by time-reversal consistency (TRC, \cref{si:trc}).
We use PSD because its targets need only forward evaluations of the network and no Jacobian--vector products, which keeps a training step cheap and works with fused attention kernels that lack forward-mode derivatives.
\Cref{si:train:alg:step} summarizes one training step and \cref{si:train:tab:hyper} lists all settings.

\begin{algorithm}[t]
\caption{One training step of our UHFM, with graphs $\mathcal{B}_0$ trained at $\t=0$ and $\mathcal{B}_+$ at $\t>0$. In each short step, $\hdisp_\params^{\mathrm{corr}}$ denotes the prediction corrected to conserve total linear and angular momentum and keep the center-of-mass velocity constant. Norms are shorthand for the weighted per-graph errors in \cref{si:train:eq:objective}, and $\mathrm{sg}$ is the stop-gradient operator.}\label{si:train:alg:step}
\begin{algorithmic}[1]
\Input UHFM $\hdisp_\params$, batch of $(\pos,\force)$, timestep distribution $q(\tau)$, maximal timestep $\t_{\max}$
\State Draw momenta $\mom$, set $\state\gets(\pos,\mom)$, split the batch into $\mathcal{B}_0$ and $\mathcal{B}_+$
\Statex {\color{ForceMatching}\textit{Tangent matching on $\mathcal{B}_0$}}
\State ${\color{ForceMatching}\mathcal{L}_{\mathrm{TM}}}\gets\|\hdisp_\params(\state,0)-(\mom/\mass,\force)\|^2$ \Comment{velocities and force labels}
\Statex {\color{SelfDistillation}\textit{Self-distillation on $\mathcal{B}_+$}}
\State $\t\gets\tau\,\t_{\max}$ with $\tau\sim q(\tau)$, \ $\s\gets\eta\,\t$ with $\eta\sim\mathcal{U}(0.3,0.7)$ \Comment{timestep and split}
\State $\hdisp_1\gets\hdisp_\params^{\mathrm{corr}}(\state,\s)$, \ $\hdisp_2\gets\hdisp_\params^{\mathrm{corr}}(\state+\s\,\hdisp_1,\t-\s)$ \Comment{two short steps}
\State $(\mvel,\mforce)\gets\mathrm{sg}[\eta\,\hdisp_1+(1-\eta)\,\hdisp_2]$ \Comment{average as target}
\State ${\color{SelfDistillation}\mathcal{L}_{\mathrm{PSD}}}\gets\|\hdisp_\params(\state,\t)-(\mvel,\mforce)\|^2$ \Comment{one long step}
\State $(\pos',\mom')\gets\state+\t\,(\mvel,\mforce)$ \Comment{endpoint of the short steps}
\State ${\color{SelfDistillation}\mathcal{L}_{\mathrm{TRC}}}\gets\|\hdisp_\params(\pos',-\mom',\t)-(-\mvel,\mforce)\|^2$ if $\t\le\t_{\mathrm{TRC}}$, else $0$ \Comment{reversed step}
\State $\mathcal{L}(\params)\gets{\color{ForceMatching}\lambda_{\mathrm{TM}}\mathcal{L}_{\mathrm{TM}}}+{\color{SelfDistillation}\lambda_{\mathrm{SD}}(\mathcal{L}_{\mathrm{PSD}}+\mathcal{L}_{\mathrm{TRC}})}$ \Comment{total loss}
\end{algorithmic}
\end{algorithm}

\begin{table}[t]
\caption{Settings for training our UHFM. Batch sizes are per GPU.
}\label{si:train:tab:hyper}
\fontsize{8}{9.5}\selectfont
\begin{tabular*}{0.485\textwidth}[t]{@{}l@{\extracolsep{\fill}\hspace{0.5em}}l@{}}
\toprule
\multicolumn{2}{@{}l}{\textit{Data and model}}\\
Training set & 3\,856\,645 (SO3LR train)\\
Monitoring set & 38\,436 (SO3LR test)\\
Graphs per GPU & ${\le}\,96$ at $\t=0$, ${\le}\,32$ at $\t>0$\\
Network & PET, FlashMD hyperparameters\\
\midrule
\multicolumn{2}{@{}l}{\textit{Inputs}}\\
Temperature & $\mathcal{N}(500\,\mathrm{K},(150\,\mathrm{K})^2)$, $T\ge0$\\
Net momentum & removed, $T$ restored\\
Angular momentum & not removed\\
Zero momenta & 25\,\% of graphs\\
Rotation & random, one per graph\\
Force labels & clipped at $50\,\mathrm{eV}/\text{\AA}$\\
\midrule
\multicolumn{2}{@{}l}{\textit{Timesteps}}\\
$\tau=\t/\t_{\max}(n)$ & $\tfrac{2}{3}\,\mathcal{B}(1,2)+\tfrac{1}{3}\,\mathcal{U}(0,1)$\\
$\t_{\max}(n)$ & $1\,\mathrm{fs}\to\t_{\max}$, geometric, 10\,\% of steps\\
PSD split & $\eta\sim\mathcal{U}(0.3,0.7)$\\
\bottomrule
\end{tabular*}\hfill
\begin{tabular*}{0.485\textwidth}[t]{@{}l@{\extracolsep{\fill}\hspace{0.5em}}l@{}}
\toprule
\multicolumn{2}{@{}l}{\textit{Loss}}\\
Units & eV, \AA, amu (time unit ${\approx}\,10.18$\,fs)\\
Batch weights & $\lambda_{\mathrm{TM}}=0.75$, $\lambda_{\mathrm{SD}}=0.25$\\
Term weights & 1, velocity at $\t>0$: 3\\
Weighting $\psi$ & $c=10^{-3}$ \\
\midrule
\multicolumn{2}{@{}l}{\textit{Optimization}}\\
Optimizer & Adam, $\beta=(0.9,0.95)$, $\epsilon=10^{-8}$\\
Weight decay & none\\
Learning rate & $10^{-6}\to10^{-4}$ (1\,\%), cosine $\to10^{-8}$\\
Gradient clipping & global norm 15\\
Precision & float32, TF32 matrix products\\
\midrule
\multicolumn{2}{@{}l}{\textit{Run}}\\
$\t_{\max}$, $\t_{\mathrm{TRC}}$ & 25\,fs, 20\,fs\\
Epochs, steps & 400, ${\approx}1.57\times10^{6}$\\
Graphs per step & ${\approx}980$\\
Hardware, time & 8 NVIDIA H200 GPUs, ${\approx}36$\,h\\
\bottomrule
\end{tabular*}
\end{table}

\textbf{Objective.}
Instead of evaluating every term on every graph, we split each batch, so that the three additional network evaluations that PSD and TRC need are spent on only a quarter of the graphs.
Each optimizer step draws up to 96 structures per GPU for the set $\mathcal{B}_0$ of graphs evaluated at $\t=0$ and up to 32 for the set $\mathcal{B}_+$ evaluated at $\t>0$, summing to a total of up to 128.
For a residual $\delta=(\delta^{\vel},\delta^{\force})$ on a graph with $N$ atoms, we use the per-graph errors $\ell^{\vel}=(3N)^{-1}\sum_i m_i\|\delta^{\vel}_i\|^2$ and $\ell^{\force}=(3N)^{-1}\sum_i\|\delta^{\force}_i\|^2$, weighting the velocity residual by the atomic masses as in \citet{ripken2026learning}.
The loss on each GPU is
\begin{equation}
\begin{aligned}
\mathcal{L}(\params)=\,
&{\color{ForceMatching}\frac{\lambda_{\mathrm{TM}}}{|\mathcal{B}_0|}\sum_{g\in\mathcal{B}_0}\Bigl(\psi\bigl(\ell^{\vel}_{\mathrm{TM},g}\bigr)+\psi\bigl(\ell^{\force}_{\mathrm{TM},g}\bigr)\Bigr)}
+{\color{SelfDistillation}\frac{\lambda_{\mathrm{SD}}}{|\mathcal{B}_+|}\sum_{g\in\mathcal{B}_+}\Bigl(3\,\psi\bigl(\ell^{\vel}_{\mathrm{PSD},g}\bigr)+\psi\bigl(\ell^{\force}_{\mathrm{PSD},g}\bigr)\Bigr)}\\
+\,&{\color{SelfDistillation}\frac{\lambda_{\mathrm{SD}}}{|\mathcal{B}_+|}\sum_{g\in\mathcal{B}_+,\;\t_g\le\t_{\mathrm{TRC}}}\Bigl(3\,\psi\bigl(\ell^{\vel}_{\mathrm{TRC},g}\bigr)+\psi\bigl(\ell^{\force}_{\mathrm{TRC},g}\bigr)\Bigr)},
\qquad
\psi(\ell)=\frac{\ell}{\mathrm{sg}\bigl[\sqrt{\ell+c}\,\bigr]},
\end{aligned}
\label{si:train:eq:objective}
\end{equation}
where $\mathrm{sg}$ is the stop-gradient, $c=10^{-3}$, $\lambda_{\mathrm{TM}}=0.75$ and $\lambda_{\mathrm{SD}}=0.25$. We weight the velocity terms at $\t>0$ three times as strongly as the force terms.
All quantities are in eV, \AA{} and amu, so that time is measured in units of $\text{\AA}\,(\mathrm{amu}/\mathrm{eV})^{1/2}\approx10.18\,\mathrm{fs}$. Both $c$ and the weights refer to these units.
The weighting $\psi$ acts on each term of each graph separately (see \emph{Robust loss weighting} below).
For per-graph errors well below $c$, $\psi(\ell)\approx\ell/\sqrt{c}$ and the weights above act as ordinary loss weights, while graphs with larger errors are down-weighted.
Neither PSD nor TRC uses the labels of the graphs in $\mathcal{B}_+$, which contribute only their geometries as starting points.

\textbf{Inputs.}
Static structures carry no momenta, so, as in \citet{ripken2026learning}, each graph receives Maxwell--Boltzmann momenta at its own temperature $T\sim\mathcal{N}(500\,\mathrm{K},(150\,\mathrm{K})^2)$, clipped at zero, from which the center-of-mass momentum is removed before the momenta are rescaled to their previous kinetic temperature.
Because this sampling almost never produces $\mom=\mathbf{0}$, 
which is interesting as the limiting case in which a step is driven by the forces alone, we set all momenta of a graph to zero with probability $0.25$.
Since the network is not rotationally equivariant (\cref{si:arch}), we use data augmentation during training by jointly rotating positions, momenta and force labels randomly.
Force labels with a norm above $50\,\mathrm{eV}/\text{\AA}$ are downscaled to this threshold.

All self-distillation targets are built from the network's own predictions, which tangent matching anchors only at $\t=0$, so we let the range of steps grow during training.
Each graph in $\mathcal{B}_+$ draws its own step $\t=\tau\,\t_{\max}(n)$ with $\tau\sim q(\tau)=\sfrac{2}{3}\,\mathcal{B}(1,2)+\sfrac{1}{3}\,\mathcal{U}(0,1)$, where $n$ counts accepted updates and $\t_{\max}(n)=\t_0\,(\t_{\max}/\t_0)^{\min(n/n_{\mathrm{w}},1)}$ grows geometrically from $\t_0=1\,\mathrm{fs}$ to its final value $\t_{\max}$ during the first tenth $n_{\mathrm{w}}$ of the scheduled optimizer steps.
Short steps keep the targets close to the anchor, where the flow map is determined to first order by the instantaneous velocity and force. Since PSD composes the target of a step from two shorter ones, the range can grow once shorter steps are accurate, and the geometric schedule spends the same number of updates on every doubling of $\t_{\max}(n)$.

\textbf{Targets.}
Drawing the PSD split $\eta\sim\mathcal{U}(0.3,0.7)$, with a first sub-step $\s=\eta\t$, imposes the semigroup condition of \cref{eq:psd-condition} for a range of ratios of the two sub-steps rather than for halving alone.
Both sub-steps are taken by the current network without gradient. We correct each of them such that linear and angular momentum are conserved and the center of mass moves at constant velocity, as it must for the isolated molecules in the training set.
Because the network generates the intermediate state $\tilde{\state}$, we rebuild its neighbor list, the pairs within $4.5\,\text{\AA}$, before the second sub-step, since the list of the sampled geometry would miss pairs that moved into the cutoff, whereas pairs that left it are masked by the network.
TRC (\cref{si:trc}) trains the network to retrace the two sub-steps in a single step, for $\t\le\t_{\mathrm{TRC}}$. At the endpoint, the momenta are reversed, the neighbor list is rebuilt, and gradients flow only through the reversed evaluation.

We train on all 3\,856\,645 structures of the SO3LR training set~\cite{kabylda2025molecular} and use its 38\,436 test structures (TorsionNet500~\cite{rai2022torsionnet}, QM7-X~\cite{hoja2021qm7}, GEMS~\cite{unke2024biomolecular} and MD22~\cite{chmiela2023accurate} subsets) only to monitor the loss, without early stopping or checkpoint selection.
Optimizer settings are listed in \cref{si:train:tab:hyper}. Simulations use the final weights $\params$.

\textbf{Robust loss weighting.}\label{si:loss}
To limit the contribution from configurations with large errors, we follow
\citet{ripken2026learning} and use weights from consistency and mean-flow
training~\cite{song2024improved,geng2024consistency,geng2025mean}.
The force and velocity terms average the squared residuals over atoms and
Cartesian components, multiplying each squared velocity residual by its
atomic mass.
Every per-graph term $\ell$ is divided by the stop-gradient factor
$\mathrm{sg}[\sqrt{\ell+c}]$, with $c=10^{-3}$, including force matching at
$\t=0$.

The SO3LR models studied in QCell~\cite{kabylda2026qcell} use the same $\alpha=1$
member of Barron's family~\cite{barron2019general}, the Charbonnier or
pseudo-Huber loss $\rho(r;1,s)=\sqrt{1+(r/s)^2}-1$.
Both approaches robustify each term before applying fixed outer coefficients,
with a quadratic penalty for small errors and a linear penalty for large
errors. For a per-graph root-mean-square (RMS) residual $r=\sqrt{\ell}$,
the chain rule gives
\begin{equation}
    \nabla_{\params}\frac{\ell}{\mathrm{sg}\!\left[\sqrt{\ell+c}\right]}
    =\frac{\nabla_{\params}\ell}{\sqrt{\ell+c}}
    =\nabla_{\params}\!\left[2\sqrt{c}\,
      \rho\!\left(r;1,\sqrt{c}\right)\right].
    \label{si:loss:eq:gradient}
\end{equation}
The two expressions yield identical parameter gradients despite their
different values. A denominator $(\ell+c)^p$ gives $\alpha=2-2p$ and
$s=\sqrt{c/(2p)}$ for $p>0$.

\begin{figure}[t]
    \centering
    \includegraphics{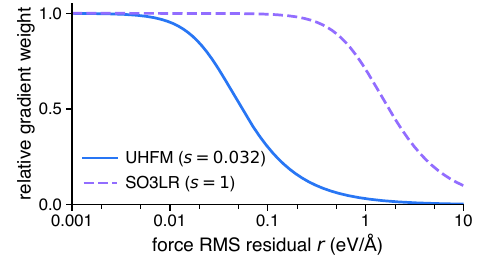}
    \caption{The same loss shape acts at different force-error scales.
    Gradient weights divided by their small-error limits,
    $(1+r^2/s^2)^{-1/2}$, for HFM ($s=\sqrt{c}$) and SO3LR ($s=1\,\mathrm{eV}/\text{\AA}$).
    The SO3LR curve uses the released componentwise loss, assuming all
    Cartesian residuals have magnitude $r$.}
    \label{si:loss:fig:robust}
\end{figure}

The losses differ in which errors share a weight.
In the released SO3LR training code for QCell~\cite{kabylda2026qcell}, force residuals
are weighted componentwise with $s_Q=1\,\mathrm{eV}/\text{\AA}$.
The gradient-equivalent HFM force penalty and the released SO3LR force
penalty, before fixed outer coefficients, are
\begin{equation}
    \widetilde{\mathcal{L}}_F^{\mathrm{HFM}}
    =\frac{1}{G}\sum_g2\sqrt{c}\,\rho(r_g;1,\sqrt{c}),
    \qquad
    \mathcal{L}_F^{\mathrm{SO3LR}}
    =\frac{1}{G}\sum_g\frac{1}{3N_g}
      \sum_{i,a}2\rho(e_{gia};1,s_Q).
    \label{si:loss:eq:force-comparison}
\end{equation}
Here $G$ is the number of graphs, $N_g$ is the number of atoms in graph $g$,
and $e_{gia}$ is the force residual for atom $i$ and component $a$, with
$r_g^2=(3N_g)^{-1}\sum_{i,a}e_{gia}^2$.
The SO3LR scale would leave typical QCell
force errors nearly quadratic, whereas our crossover is
$\sqrt{c}\simeq0.032\,\mathrm{eV}/\text{\AA}$ (\cref{si:loss:fig:robust}).
A single badly predicted atom can raise $r_g$ and down-weight well-predicted
atoms in the same graph, whereas a componentwise penalty suppresses only the
large-error components. The same rule applies to the consistency terms,
whose targets are model predictions.

The weighting limits the effect of high-error batches even late in training.
In the final 20 epochs, the $5\%$ of batches with the largest force-matching
errors carried $65\%$ of the squared loss but only $9\%$ of the weighted loss.
For the PSD and TRC terms, the weighting reduces this share from
$26$--$73\%$ to $7$--$16\%$.

\subsection{Simulation}\label{si:sim}
To compose learned propagation with standard sampling schemes, we replace their deterministic Hamiltonian block by our UHFM, leaving the thermostat, timestep controller and replica exchanges outside it.

\textbf{Thermostatted propagation.}
An OBABO placement needs only one UHFM call per timestep, whereas a central thermostat, as in BAOAB~\cite{leimkuhler2013rational}, would require two learned half-interval propagations. We therefore place the learned update between two Ornstein--Uhlenbeck half-steps (\cref{si:sim:alg:nvt})~\cite{bussi2007accurate}, $\mathcal O_{\t/2}(\mom)_i=a\mom_i+\sqrt{(1-a^2)m_i k_\mathrm BT}\,\boldsymbol\xi_i$, where $a=e^{-\t/(2\tau)}$, $\tau$ is the thermostat time constant and each half-step uses independent $\boldsymbol\xi_i\sim\mathcal N(0,\mathbf I_3)$.

To prevent orientation-dependent errors from accumulating coherently, we rotate positions and momenta by a fresh uniform rotation for each replica and step, then rotate the predicted increments back. The resulting stochastic update is rotation-equivariant in distribution. Because predicted mean forces need not sum to zero, the drift filter corrects the learned contribution to center-of-mass motion, suppressing flying-ice-cube artifacts~\cite{harvey1998flying,bigi2025flashmd}.%

With the exact flow, the thermostat and filters preserve the canonical distribution at any fixed $\t$, and replica exchanges preserve the product of canonical rung distributions~\cite{sugita1999replica}. Sampling bias introduced by the learned map then comes from its energy error and its change of phase-space volume.

\textbf{Adaptive control.}
To concentrate integration steps on transitions, a controller selects $\t$ from molecular coordinates and passes it to the UHFM and both thermostat half-steps (\cref{si:sim:tab:protocols}). A crossing within a coarse step is detected only afterward.

Free energies $F_B=-k_\mathrm BT\log P(B)+C$ follow from the fraction $P(B)$ of samples in each of the equal-sized bins. For the adaptive paracetamol simulations, we only use the states on a fixed $25\,\mathrm{fs}$ grid, so that all samples have equal weight. The first coarse step after a fine period is shortened to return to this grid.

\begin{algorithm}[t]
\caption{One Langevin (NVT) step with our UHFM. $\mathcal O_{\t/2}$ is the thermostat half-step, and $\pos_\mathrm{cm}$ and $\vel_\mathrm{cm}$ are the center-of-mass position and velocity before the update.}\label{si:sim:alg:nvt}
\begin{algorithmic}[1]
\Input UHFM $\hdisp_\params$, state $(\pos,\mom)$, masses $m_i$, timestep $\t$, temperature $T$
\State $\mom\gets\mathcal O_{\t/2}(\mom)$ \Comment{thermostat}
\State Draw a random rotation $R\in\mathrm{SO}(3)$
\State $(\mvel,\mforce)\gets R^\top\hdisp_\params(R\pos,R\mom,\t)$ \Comment{one network call}
\State $(\pos^\prime,\mom^\prime)\gets(\pos,\mom)+\t\,(\mvel,\mforce)$
\State $\pos_i^\prime\gets\pos_i^\prime-\pos_\mathrm{cm}^\prime+\pos_\mathrm{cm}+\t\vel_\mathrm{cm}$, \quad $\mom_i^\prime\gets\mom_i^\prime+m_i(\vel_\mathrm{cm}-\vel_\mathrm{cm}^\prime)$ \Comment{drift removal}
\State $\mom^\prime\gets\mathcal O_{\t/2}(\mom^\prime)$ \Comment{thermostat}
\Output $(\pos^\prime,\mom^\prime)$
\end{algorithmic}
\end{algorithm}

\begin{table}[t]
\caption{Simulation protocols. R and D denote random rotation and drift removal.
}
\label{si:sim:tab:protocols}
\small
\setlength{\tabcolsep}{4pt}
\begin{tabular*}{\linewidth}{@{}l@{\extracolsep{\fill}}ccccl@{}}
\toprule
System and propagator & $\t$ (fs) & $T$ (K) & $\tau$ (fs) & Runs $\times$ ns & Filters\\
\midrule
Malondialdehyde (MDA), UHFM      & $10/0.5$  & 300 & 100 & $5\times2$       & R, D\\
Paracetamol, UHFM                & $25/0.5$  & 500 & 100 & $3\times3$       & R, D\\
Alanine dipeptide, UHFM--REMD    & $25$      & $300$--$700$ & 100 & $6\times8\times25$ & R, D\\
Ac-Ala15-NMe, UHFM              & $25$      & 300 & 500   & $1\times1$                & R, D\\
Ac-Ala15-NMe, SO3LR      & $0.5$     & 300 & 500 & $1\times1$      & --\\
Ac-Ala15-NMe, MACE-OFF24(M)      & $0.5$     & 300 & 500 & $1\times1$      & --\\
Ac-Ala15-NMe, PET FF      & $0.5$     & 300 & 500 & $1\times1$      & --\\
Water box, UHFM    & $25$      & 300 & 100 & $3 \times 0.01$            & --\\
FKBP12--DMSO in water, UHFM       & $15$      & 310 & 100 & $2\times24.9$    & R, D\\
$\beta$-Cyclodextrin in water, UHFM & $25$   & 300 & 100 & $4\times100$     & R, D\\
\bottomrule
\end{tabular*}
\par\smallskip
\begin{minipage}{\linewidth}\footnotesize
\leftskip=0pt \rightskip=0pt \parfillskip=0pt plus 1fil\relax
For MDA, $\delta=d(\mathrm{O_1H})-d(\mathrm{O_2H})$. Fine mode starts at $|\delta|<0.4\,\text{\AA}$ or a sign change, and ends at $|\delta|>0.6\,\text{\AA}$ after at least 30 fine steps ($15\,\mathrm{fs}$).
Paracetamol basins have radius $0.8\,\mathrm{rad}$ around $\{0,\pi\}^2$ in $(\varphi,\psi)$. Steps are fine outside the basins and become coarse again within $0.65\,\mathrm{rad}$ of a basin center.\par\smallskip
The REMD count is ladders $\times$ rungs $\times$ ns, with geometrically spaced temperatures between the listed endpoints.
Swaps are proposed every 30 steps ($0.75\,\mathrm{ps}$), states are stored every $150\,\mathrm{fs}$, and the first $2.5\,\mathrm{ns}$ is excluded from population analysis.
\end{minipage}
\end{table}

\section{Experimental Setup}

\subsection{Adaptive Timesteps}\label{si:exp-details-adaptive-timestep}
Equilibrium simulations spend most of their computational effort on thermal fluctuations within local potential energy minima, whereas transitions between these minima are rare, but carry crucial information to understand transition pathways. This section describes how we choose the timestep in the adaptive paracetamol simulations of \cref{sec:sec:temporal-resolution} (\figpanel{fig:rare_events}{c}). The settings for malondialdehyde are given in \cref{si:sim:tab:protocols}.

The minima themselves can be located at low computational cost with conformer search and local optimization~\cite{pracht2024crest,riniker2015better,goedecker2004minima} or more recent machine-learning based methods~\cite{frank2026sampling,hassan2024flow}, but resolving the transitions between them requires extensive integration. We therefore define a basin around each pre-identified minimum as the region within a fixed radius of $0.8\,\text{rad}$ in the space of the two torsion angles $(\varphi,\psi)$. This definition requires no knowledge of the curvature of the potential energy surface.
The adaptive step size of our UHFM is set to $\t_{\max}=25\,\text{fs}$ while the configuration lies inside a basin around a local minimum, and to $\t_{\min} = 0.5\,\text{fs}$ once it leaves, effectively recovering standard integration with high resolution. It returns to $\t_{\max}$ once the configuration is within $0.65\,\text{rad}$ of a minimum. We obtain the free-energy surface from the states on the $25\,\text{fs}$ grid (\cref{si:sim}) and the transition paths from crossings that are fully resolved at $0.5\,\text{fs}$ in the same simulations.

\subsection{Enhanced Sampling via Temperature Replica Exchange}\label{si:remd}

\textbf{Simulation protocol.}
We compare six independent runs with replica exchange and six without. Each run comprises eight replicas of alanine dipeptide in vacuum at temperatures spaced geometrically from $300$ to $700\,\mathrm{K}$. We propagate each replica for $25\,\mathrm{ns}$ using the same UHFM with a $25\,\mathrm{fs}$ timestep (\cref{si:sim:tab:protocols}). Both conditions therefore require the same number of UHFM evaluations, but exchange additionally requires SO3LR energy evaluations.

\textbf{Exchange moves.}
All replicas start from the same geometry. We allow them to relax independently for $15\,\mathrm{ps}$ before proposing exchanges every 30 steps ($0.75\,\mathrm{ps}$). We pair neighboring temperatures, alternating between four pairs starting at the lowest temperature and three starting at the second lowest. We accept an exchange between temperatures $T_i$ and $T_j$ with probability~\cite{sugita1999replica}
\begin{equation}
  P_{\mathrm{acc}}
  = \min\!\left[\,1,\; \exp\!\big((\beta_i-\beta_j)(U_i-U_j)\big)\right],
  \label{eq:remd-acceptance}
\end{equation}
where $\beta_i=1/(k_\mathrm{B}T_i)$ and $U_i$ is the SO3LR potential energy of the configuration at $T_i$. On acceptance, we multiply the momenta of the configuration moving from $T_i$ to $T_j$ by $\sqrt{T_j/T_i}$ and those of the other configuration by the reciprocal factor.

In principle, we could train an additional energy prediction head on the UHFM using the potential energies already available in the training dataset. A single network evaluation could then provide both the propagated state and the potential energy needed for replica exchange, removing the need for a separate \gls{MLFF}.

\textbf{Analysis at fixed temperature.}
We discard the first $2.5\,\mathrm{ns}$ of each run and group the remaining configurations by the temperature at which they were sampled, irrespective of which replica visited that temperature. For the free-energy surfaces in \figpanel{fig:replica_exchange}{c}, we pool the $(\varphi,\psi)$ histograms across the six runs per condition at $300\,\mathrm{K}$. For \figpanel{fig:replica_exchange}{d}, we instead compute the fraction of samples with $0.3<\varphi<2.0\,\mathrm{rad}$ separately for each run and temperature. We report the mean and its standard error across runs. At $300\,\mathrm{K}$, all six runs with exchange visit this basin, compared with none of the six runs without exchange.

\subsection{Benchmark on 40 Organic Molecules}\label{si:bio}
We compare the distributions sampled by UHFM with those of PET FF and
SO3LR~\cite{kabylda2025molecular}. PET FF is the reference for the free-energy
comparisons, and DFT provides the reference for the short C--H trajectories.
The 40 neutral, closed-shell molecules contain
only C, H, N, O, P and S. The seven classes
(\cref{si:bio:tab:classes}) were fixed before any of these simulations were run,
excluding chemistry poorly represented by SO3LR, including cyclic sugars, nucleosides, drug-like aromatics and
halogenated aliphatic groups. Selection thus favors well-covered chemistry
with non-trivial rotamers, ring puckers, hydrogen bonds or proton transfer.

\textbf{Collective variables.} We describe each molecule by two collective variables, which span its free-energy map (\cref{si:bio:tab:cvs}). The per-molecule figures highlight the corresponding atoms.

\begin{table}[ht]
\centering\small
\caption{The seven chemistry classes, their representation in the benchmark and
the range of system sizes, including hydrogens.}
\label{si:bio:tab:classes}
\begin{tabular}{@{}lcc@{}}
\toprule
Class & $n$ & Size (atoms) \\
\midrule
Capped peptides (Ac-X-NHMe, di- and tetrapeptides) & 12 & 12--52 \\
Free amino acids and a tripeptide & 5 & 10--37 \\
Aromatic compounds & 5 & 13--27 \\
Aliphatic chains, ethers, esters, fatty acids & 8 & 16--54 \\
Alcohols, polyols, cyclic ethers, carboxylic acids & 5 & 8--26 \\
Sulfur and phosphorus motifs (disulfides and phosphate ester) & 3 & 10--26 \\
Intramolecular hydrogen bonding and proton transfer & 2 & 15--16 \\
\bottomrule
\end{tabular}
\end{table}

\begin{table}[ht]
\centering
\caption{The two collective variables of each benchmark molecule, in the notation of the per-molecule figures. $d$ denotes distances, $\angle$ a bond angle, and all other variables are torsions.}
\label{si:bio:tab:cvs}
\footnotesize
\begin{tabular}{@{}lll@{}}
\toprule
Molecule & Horizontal axis & Vertical axis \\
\midrule
N-Methylacetamide & $\omega$ (C--C--N--C) & $\tau_\mathrm{HNCO}$ (H--N--C=O) \\
Capped Gly, Ala, Ser, Pro, Val, Met, His, Phe & $\varphi$ (C--N--C$_\alpha$--C) & $\psi$ (N--C$_\alpha$--C--N) \\
Ac-Ala-Ala-NHMe & $\varphi_1$ of the first Ala & $\psi_1$ of the first Ala \\
Ac-Gly-Pro-NHMe & $\varphi_\mathrm{Pro}$ & $\psi_\mathrm{Pro}$ \\
Ac-Ala$_4$-NHMe & $\varphi_2$ of the second Ala & $\psi_2$ of the second Ala \\
\midrule
Glycine & $\tau_\mathrm{NCCO}$ (N--C$_\alpha$--C=O) & $d_\mathrm{HN}$ (OH$\cdots$N) \\
Serine, cysteine & $\chi_1$ (N--C$_\alpha$--C$_\beta$--O/S) & $\tau_\mathrm{NCCO}$ (N--C$_\alpha$--C=O) \\
Methionine & $\chi_1$ (N--C$_\alpha$--C$_\beta$--C$_\gamma$) & $\chi_2$ (C$_\alpha$--C$_\beta$--C$_\gamma$--S) \\
Glutathione & $\chi_1$ of Cys (N--C$_\alpha$--C$_\beta$--S) & $\psi_\mathrm{Cys}$ (N--C$_\alpha$--C--N) \\
\midrule
Phenol & $\tau_\mathrm{HOCC}$ (H--O--C--C) & $\angle_\mathrm{COH}$ (C--O--H) \\
Tyramine, dopamine & $\chi_1$ (N--C--C--C$_\mathrm{ring}$) & $\chi_2$ (C--C--C$_\mathrm{ring}$--C$_\mathrm{ring}$) \\
Serotonin & $\tau_1$ (C$_{\delta1}$--C$_\gamma$--C$_\beta$--C$_\alpha$) & $\tau_2$ (C$_\gamma$--C$_\beta$--C$_\alpha$--N) \\
Ephedrine & $\tau_\mathrm{NCCO}$ (N--C--C--O) & $d_\mathrm{HN}$ (OH$\cdots$N) \\
\midrule
1,2-Dimethoxyethane & $\tau_\mathrm{OCCO}$ (O--C--C--O) & $\tau_\mathrm{COCC}$ (C--O--C--C) \\
Butyl acetate & $\tau_\mathrm{COCC}$ (C(=O)--O--C1--C2) & $\tau_\mathrm{chain}$ (O--C1--C2--C3) \\
Octanoic acid & $\tau_\mathrm{chain}$ (C6--C5--C4--C3) & $d_\mathrm{end}$ (C1$\cdots$C8) \\
Triglyme & $\tau_\mathrm{OCCO}$ of the first OCCO unit & $\tau'_\mathrm{OCCO}$ of the second OCCO unit \\
Decane & $\tau_{456}$ (C4--C5--C6--C7) & $d_\mathrm{end}$ (C1$\cdots$C10) \\
18-crown-6 & $\tau_\mathrm{OCCO}$ (O--C--C--O) & $\tau_\mathrm{CCOC}$ (C--C--O--C, adjacent) \\
Palmitic acid & $\tau_\mathrm{mid}$ (C9--C8--C7--C6) & $d_\mathrm{end}$ (C1$\cdots$C16) \\
Oleic acid & $\tau_\mathrm{allyl}$ (C7--C8--C9=C10) & $d_\mathrm{end}$ (C1$\cdots$C18) \\
\midrule
Acetic acid & $\tau_\mathrm{HOCO}$ (H--O--C=O) & $d_\mathrm{CO}$ (C=O) \\
Ethanolamine & $\tau_\mathrm{NCCO}$ (N--C--C--O) & $d_\mathrm{HN}$ (OH$\cdots$N) \\
Tetrahydrofuran & $\tau_\mathrm{CCCO}$ (C--C--C--O) & $\tau_\mathrm{CCOC}$ (C--C--O--C, adjacent) \\
Glycerol & $\tau_{12}$ (O1--C1--C2--O2) & $\tau_{23}$ (O2--C2--C3--O3) \\
D-Sorbitol & $\tau_{34}$ (C2--C3--C4--C5) & $\tau_{45}$ (C3--C4--C5--C6) \\
\midrule
Dimethyl disulfide & $\tau_\mathrm{CSSC}$ (C--S--S--C) & $d_\mathrm{SS}$ (S--S) \\
Cystine & $\tau_\mathrm{CSSC}$ (C--S--S--C) & $\chi_1$ (N--C$_\alpha$--C$_\beta$--S) \\
Triethyl phosphate (TEP) & $\tau_\mathrm{OPOC}$ (O=P--O--C) & $\tau_\mathrm{POCC}$ (P--O--C--C) \\
\midrule
Acetylacetone (enol) & $\Delta d_\mathrm{OH}=d(\mathrm{O_2H})-d(\mathrm{O_4H})$ & $d_\mathrm{OO}$ (O$_2\cdots$O$_4$) \\
Salicylic acid & $\tau_\mathrm{HOCC}$ (H--O--C--C, phenol) & $d_\mathrm{HO}$ (OH$\cdots$O=C) \\
\bottomrule
\end{tabular}
\end{table}

Twenty-eight benchmark molecules, including the five main-text examples, are
absent from the SO3LR training partition ($3,856,645$ structures),
as assessed by exact molecular-graph matching.
The twelve matches are N-methylacetamide, acetic acid,
ethanolamine, dimethyl disulfide, glycine, phenol, cysteine, serine,
tetrahydrofuran, 1,2-dimethoxyethane, Ac-Ala-Ala-NHMe and Ac-Gly-Pro-NHMe,
with 50--22\,189 fragments each. Acetylacetone occurs in training only as the
keto tautomer, while tyramine and Ac-Pro-NHMe occur in the held-out GEMS test
partition. Unlike single-residue Ac-X-NHMe, all 400 Ac-X-Y-NHMe dipeptide
sequences occur in training at 50 conformers each.

Because local chemical environments recur across molecules, we also tested whether the environment of each atom, up to three bonds away, occurs in the training set, using element-labeled Weisfeiler--Lehman labels after three refinement rounds. For 30 molecules, all atomic environments occur in training, and for the other ten, coverage ranges from 64\% to 96\% (glycerol lowest). Six of D-sorbitol's 26 atoms have three-bond environments
absent from the training set, which contains no carbohydrates.

\textbf{Simulation protocol.}
We control the starting basin by initializing the simulations from the
lowest-SO3LR-energy relaxed conformer among distance-geometry and
molecular-mechanics candidates~\cite{riniker2015better}.
We run five $2\,\mathrm{ns}$ replicas per method at $500\,\mathrm{K}$, the center
of the training temperatures, using OBABO Langevin splitting~\cite{bussi2007accurate}
with relaxation time $\tau=100\,\mathrm{fs}$. Because the thermostat damps
kinetic-energy errors within about $\tau$, this tests UHFM as a thermostatted
sampler.
Independent Maxwell--Boltzmann momenta are adjusted to zero drift and the target
kinetic temperature. We integrate PET FF and SO3LR with velocity Verlet at
$0.5\,\mathrm{fs}$ and run separate UHFM simulations at timesteps of 1, 5, 10, 15, 20 and $25\,\mathrm{fs}$.
We save both force-field trajectories at $1\,\mathrm{fs}$ intervals and sample them at the times of the UHFM steps for each free-energy comparison.
The per-molecule free-energy maps and vibrational spectra use a sampling interval of $25\,\mathrm{fs}$.

\begin{samepage}
We screen for fragmentation and suppressed bond fluctuations using 400 evenly
spaced frames per replica. ``Intact'' requires that no heavy-atom pair initially
closer than $1.95\,\text{\AA}$ exceeds $2.6\,\text{\AA}$ in more than $1\%$
of these pooled frames, and that
the mean X--H bond-length standard deviation is at least $0.75$ times the
reference value, where X--H pairs are initially within $1.3\,\text{\AA}$.
\par
\end{samepage}

\textbf{Free-energy maps.}
For each molecule we pool the five replicas on a common $60\times60$ grid.
Torsion angles follow the IUPAC convention, with trans at $\pm180^\circ$.
For each method we set the minimum free energy to zero:
$F_b/(k_\mathrm{B}T)=-\log(p_b/\max_{b'}p_{b'})$, where $p_b$ is the
probability density in an occupied bin. We compute the Jensen--Shannon
divergence from the two-dimensional bin probabilities, normalized within
the grid. A value of zero denotes identical distributions.

\textbf{Vibrational spectra.}
We divide the saved momenta by the atomic masses and remove translation
and rotation before computing mass-weighted spectra~\cite{thiemann2025forcefree,spies2026simulating}.
We normalize each replica to unit area over $0$--$600\,\mathrm{cm}^{-1}$,
average the five replicas and scale all three curves for each molecule by
their common maximum. The sampling interval gives a Nyquist wavenumber of
about $667\,\mathrm{cm}^{-1}$. Higher frequencies can therefore appear at
lower wavenumbers in all three spectra.

\textbf{One-step predictions.}
Starting from the same positions and momenta as the DFT trajectory, we
predict the C--H distance at each time with a single UHFM step. In contrast,
PET FF and SO3LR reach each time by successive $0.5\,\mathrm{fs}$ steps.

\begin{figure*}[!ht]
\centering
\includegraphics[width=\linewidth,height=.65\textheight,keepaspectratio]{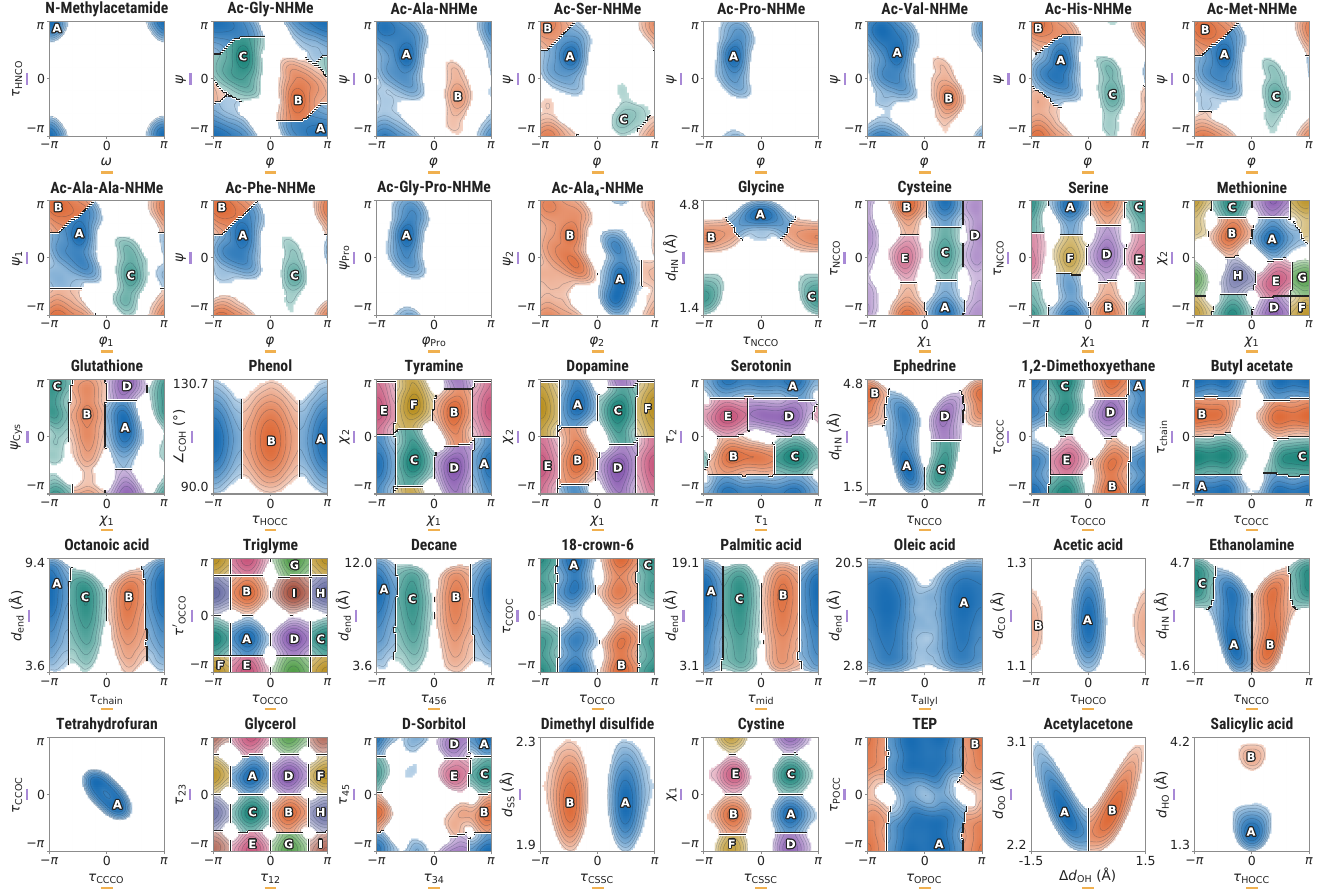}
\caption{Basins of all 40 molecules, defined on the PET FF free-energy surfaces and used for all models in \figpanel{fig:transferability}{c}. Colors distinguish basins on each PET FF surface, and letters mark minima in order of decreasing population. Opposite edges join along torsional axes. Contours are spaced by $1\,k_\mathrm{B}T$ and white regions lie more than $6.5\,k_\mathrm{B}T$ above the minimum.}
\label{fig:bio-basins}
\end{figure*}

\textbf{Basin changes across timesteps.}\label{si:basins}
The free-energy maps show where a molecule spends its time, but not how quickly it moves between conformations. For \figpanel{fig:transferability}{c}, we therefore compare how often it changes basins, the low-energy regions of the map.
We define the basins once from the PET FF simulations and use them for all models (\cref{fig:bio-basins}). After discarding the first $200\,\mathrm{ps}$ of each replica, we pool the frames sampled every $25\,\mathrm{fs}$ into a two-dimensional histogram and smooth it with a Gaussian of standard deviation 1.5 bins. Torsional axes are periodic, and the other axes are extended at fixed bin width to include all samples. From each bin, we follow the steepest descent in free energy among the eight neighbors until we reach a minimum. All bins that lead to the same minimum form a basin. Bins below $10^{-9}$ of the peak density take the assignment of the nearest bin above this threshold. To remove insignificant basins, we first merge adjacent basins if the barrier from the shallower minimum is below $1\,k_\mathrm{B}T$. We then merge each basin containing less than 1\% of PET FF samples with its neighbor across the lowest saddle. The five single-basin maps are excluded from \figpanel{fig:transferability}{c}, as their basin-change probability is zero by construction.

For each molecule and model, we compute the probability $P(\tau)$ that two frames of the same replica, separated by a lag $\tau$, lie in different basins. Short lags show how quickly a molecule leaves a basin, whereas at long lags, $P$ depends mainly on how populated the basins are. A return to the starting basin counts as no change. We average over five replicas, using 6,000 frames per replica on a common $0.3\,\mathrm{ps}$ grid. The basin-change error between two models A and B is
\begin{equation}
    \frac{1}{35}\sum_{m=1}^{35}\ \frac{1}{20}\sum_{k=1}^{20}\bigl|P^{\mathrm{A}}_m(\tau_k)-P^{\mathrm{B}}_m(\tau_k)\bigr| ,
    \label{si:basins:eq:error}
\end{equation}
averaged over 20 approximately logarithmically spaced lags $\tau_k$ from $0.3$ to $300\,\mathrm{ps}$ and over the 35 molecules $m$ with more than one basin. Each point in \figpanel{fig:transferability}{c} is this average over all lags for one UHFM timestep. At short lags ($0.3$--$9\,\mathrm{ps}$), the error with respect to PET FF rises from 1.16 percentage points for the UHFM at $10\,\mathrm{fs}$ to 2.64 at $25\,\mathrm{fs}$, compared with 0.91 for the same-seed PET FF rerun and 2.84 for SO3LR. Small errors can also arise when neither trajectory leaves its starting basin.

\subsection{Ligand--Site Separation in FKBP12}\label{si:explicit-solvent}
We start simulations from the crystal structure of FKBP12 bound to DMSO
(PDB: 1D7H)~\cite{burkhard2000xray}. We run two independent
$25\,\mathrm{ns}$ simulations at $310\,\mathrm{K}$ with a UHFM
timestep of $15\,\mathrm{fs}$ and a Langevin thermostat time
constant of $100\,\mathrm{fs}$. Both replicas start from the same
positions with independently sampled Maxwell--Boltzmann momenta.
We use periodic boundary conditions, random rotations and drift
removal (\cref{si:sim:tab:protocols}).

Following~\citet{huang2011unbinding}, we measure the minimum-image
distance between the center of mass of the ten original DMSO atoms
and the centroid of the C$\alpha$ atoms of Tyr26, Asp37, Phe46,
Val55, Ile56, Trp59, Tyr82 and Phe99. We additionally require that
the separation exceeds $15\,\text{\AA}$ for at least
$50\,\mathrm{ps}$ without protein--ligand heavy-atom contacts
below $4.5\,\text{\AA}$. We define rebinding as a subsequent return
to within $10\,\text{\AA}$ of the binding-site
center~\cite{huang2011unbinding}. We analyze positions at
$0.495\,\mathrm{ps}$ intervals and average the distance traces in
\figpanel{fig:comp-perf}{b} over $10\,\mathrm{ps}$ intervals.

Using these criteria, we observe ligand departure after
$2.77\,\mathrm{ns}$ in replica~1 and $20.75\,\mathrm{ns}$ in
replica~2. Neither trajectory exhibits subsequent rebinding
within the simulated time.

\textbf{Choice of timestep.}
We initially used the same $25\,\mathrm{fs}$ timestep as in most of our experiments. However, we observed that an oxygen atom from the surrounding water approached the DMSO sulfur, suggesting the formation of an additional S--O bond. We therefore reduced the timestep to $15\,\mathrm{fs}$, at which we observed no such modification in either trajectory. This still allows us to take steps 30 times larger than the conventional $0.5\,\mathrm{fs}$ timestep. Since our semigroup loss requires only molecular configurations and no force labels, future work could explore whether fine-tuning on configurations of the solvated complex improves stability at larger timesteps.

\subsection{Computational Performance}\label{si:perf}
This section describes how we measure the timings in \cref{sec:comp} (\figpanel{fig:comp-perf}{a}). We build the periodic water boxes by repeating smaller equilibrated boxes of 64 or 512 water molecules, and simulate all of them at $300\,\mathrm{K}$. AMBER14SB/TIP3P uses rigid water molecules and a timestep of $2\,\mathrm{fs}$, whereas MACE-OFF23(S) and SO3LR use $0.5\,\mathrm{fs}$.

We measure the wall-clock time of complete simulation steps, including neighbor-list updates. Each run is divided into cycles of up to 100 steps. We discard the first cycles as warm-up and take the median time per step over the last three. We repeat every run three times and report the median.

\section{Additional Experimental Results}
\subsection{Benchmark on 40 Organic Molecules}
\label{si:bio-additional}

\begin{figure*}[p]
\centering
\includegraphics[width=\linewidth]{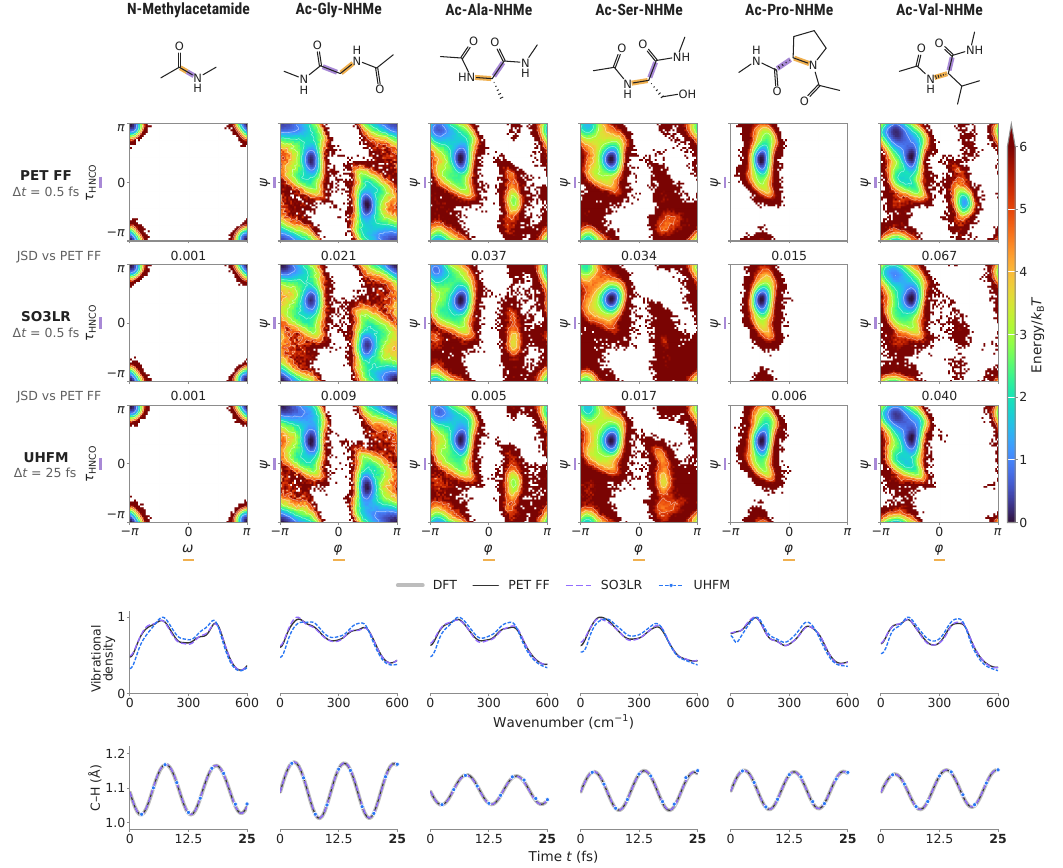}
\caption{N-methylacetamide and capped amino acids. Amber and violet identify the horizontal and vertical coordinates, respectively. Highlighted bonds mark torsions, dashed lines mark distances and an arc marks a bond angle. The PET FF, SO3LR and UHFM free-energy maps each combine five 2\,ns trajectories at 500\,K sampled on a 25\,fs grid. White bins were not visited. Each Jensen--Shannon divergence (JSD, in bits) compares the map below it with PET FF. Mass-weighted spectra use momenta sampled every 25\,fs (every 50th force-field step). The last row shows the C--H bond whose length varied most in the first DFT trajectory. Each blue dot is a single UHFM prediction from the same starting point.}
\label{si:bio:fig:1}
\end{figure*}

\begin{figure*}[p]
\centering
\includegraphics[width=\linewidth]{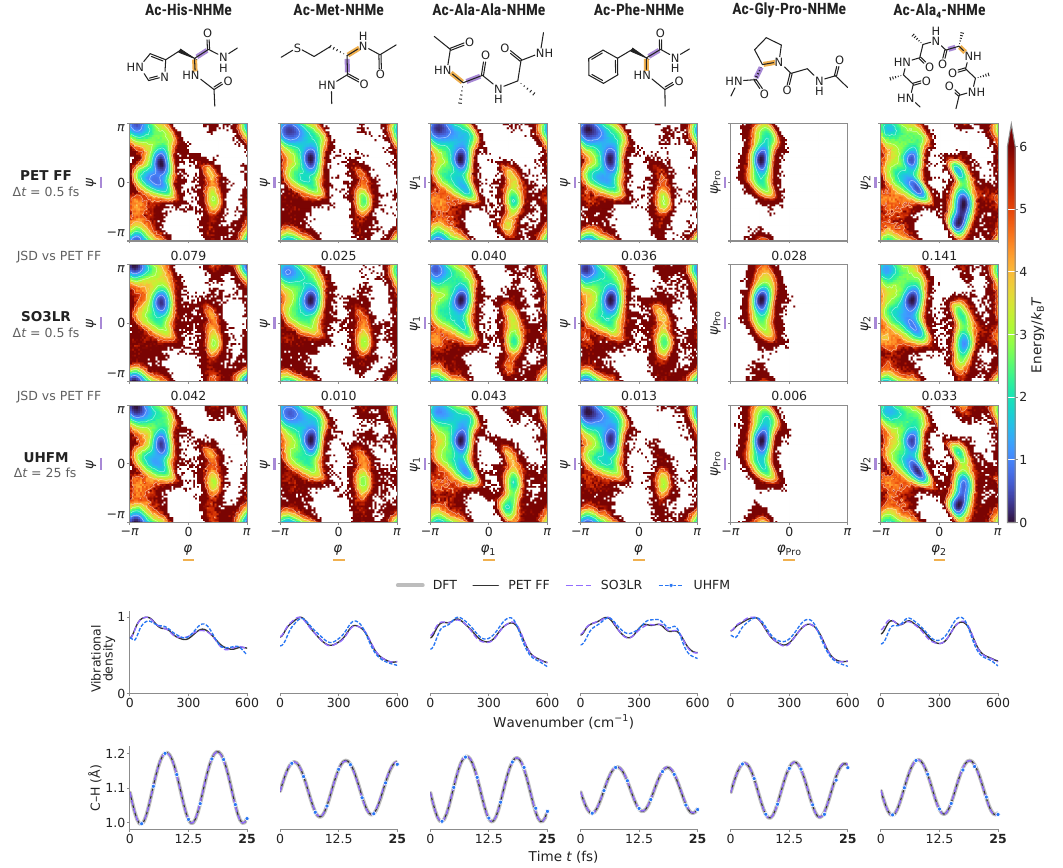}
\caption{Larger capped amino acids and peptides. The colored bonds identify which part of each chain the two angles describe. Layout and conditions as in \cref{si:bio:fig:1}.}
\label{si:bio:fig:2}
\end{figure*}

\begin{figure*}[p]
\centering
\includegraphics[width=\linewidth]{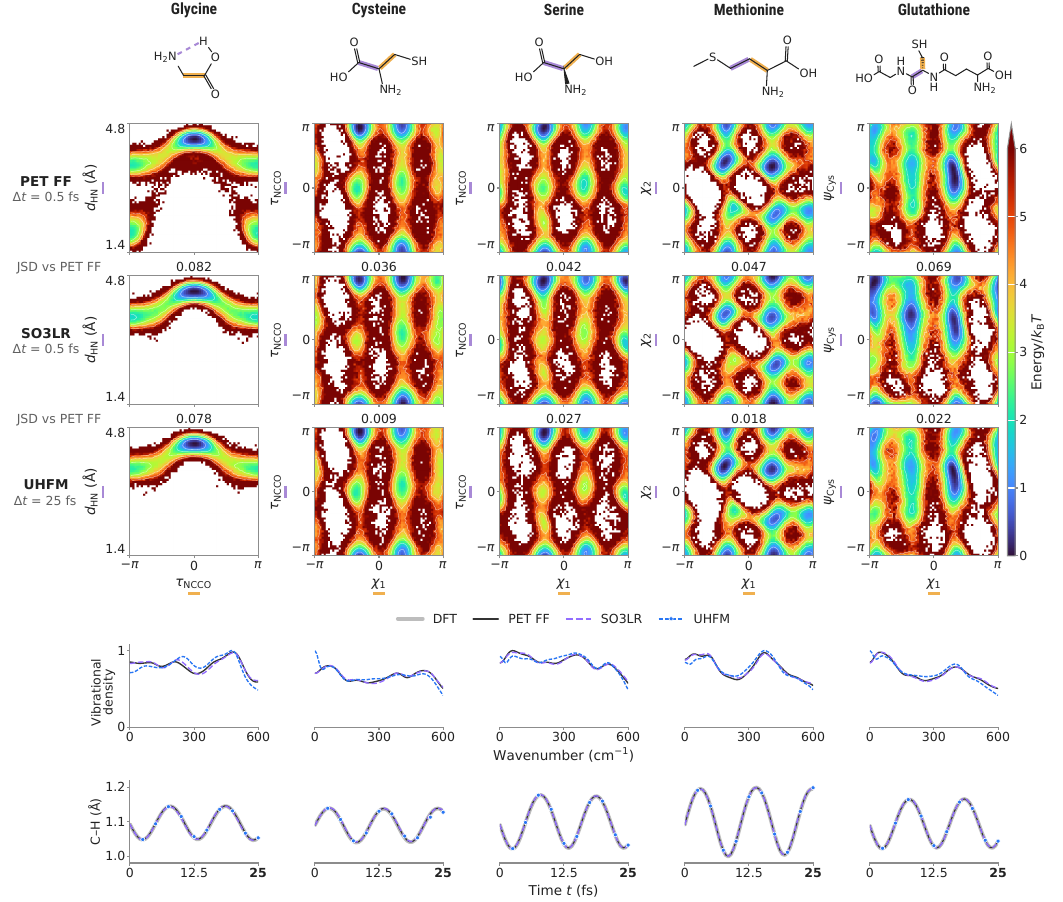}
\caption{Neutral amino acids and glutathione. For glycine, the vertical axis shows the H$\cdots$N distance. Layout and conditions as in \cref{si:bio:fig:1}.}
\label{si:bio:fig:3}
\end{figure*}

\begin{figure*}[p]
\centering
\includegraphics[width=\linewidth]{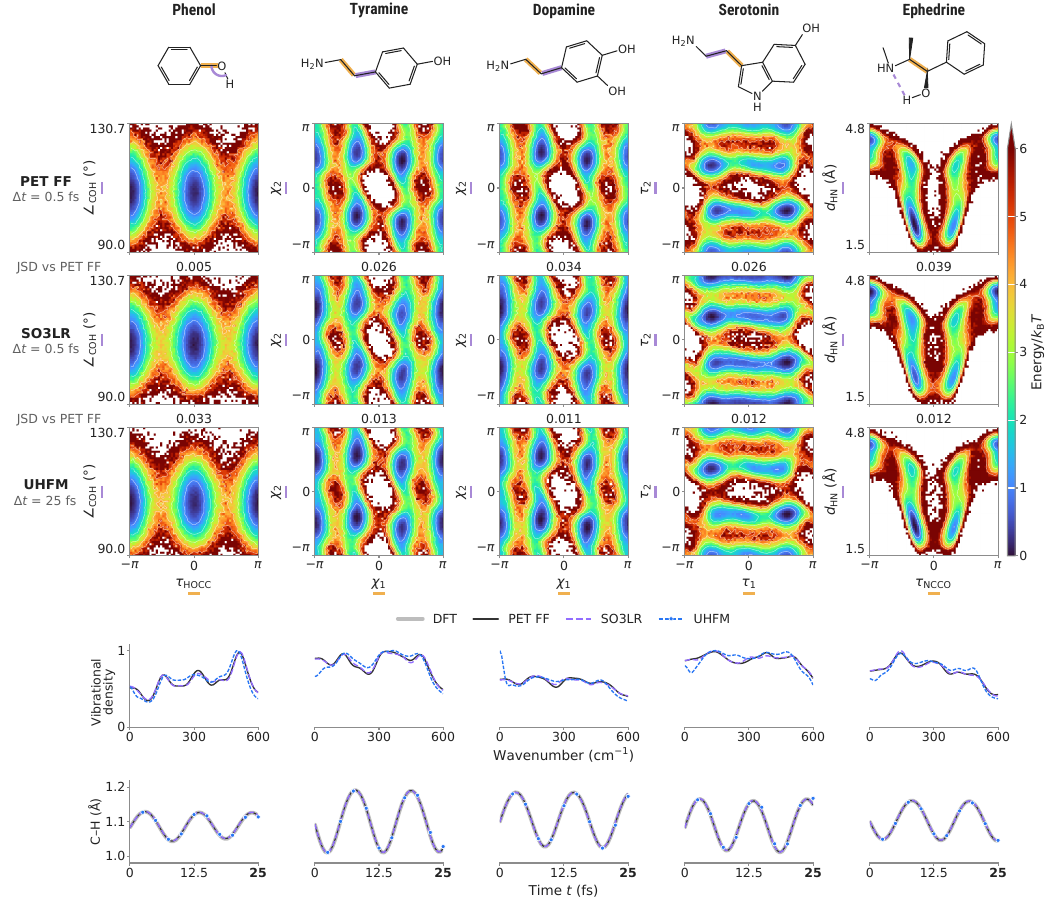}
\caption{Aromatic compounds: phenol, tyramine, dopamine, serotonin and ephedrine. The vertical axis shows the C--O--H angle for phenol and the H$\cdots$N distance for ephedrine. Layout and conditions as in \cref{si:bio:fig:1}.}
\label{si:bio:fig:4}
\end{figure*}

\begin{figure*}[p]
\centering
\includegraphics[width=\linewidth]{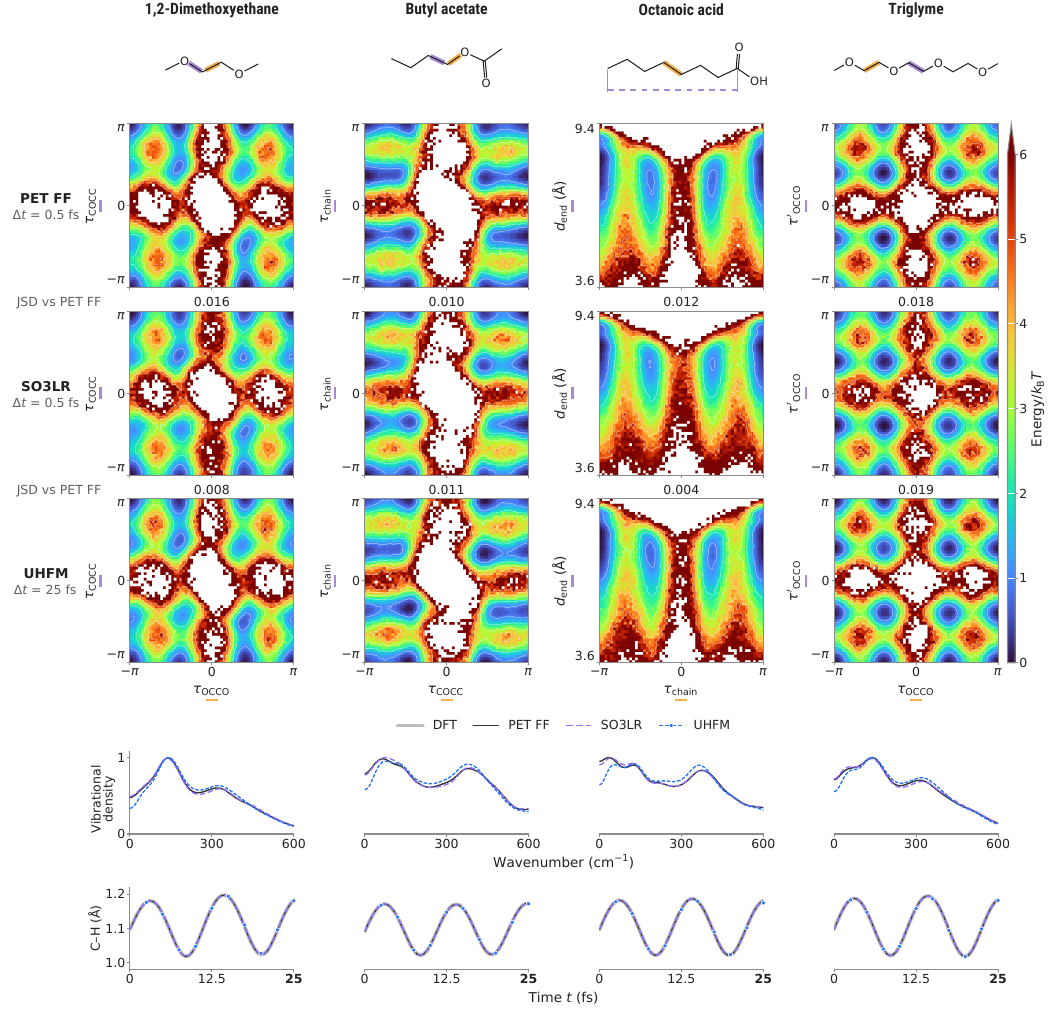}
\caption{Short-chain ethers, an ester and a fatty acid. For triglyme, the two angles describe rotations about different C--C bonds. Layout and conditions as in \cref{si:bio:fig:1}.}
\label{si:bio:fig:5}
\end{figure*}

\begin{figure*}[p]
\centering
\includegraphics[width=\linewidth]{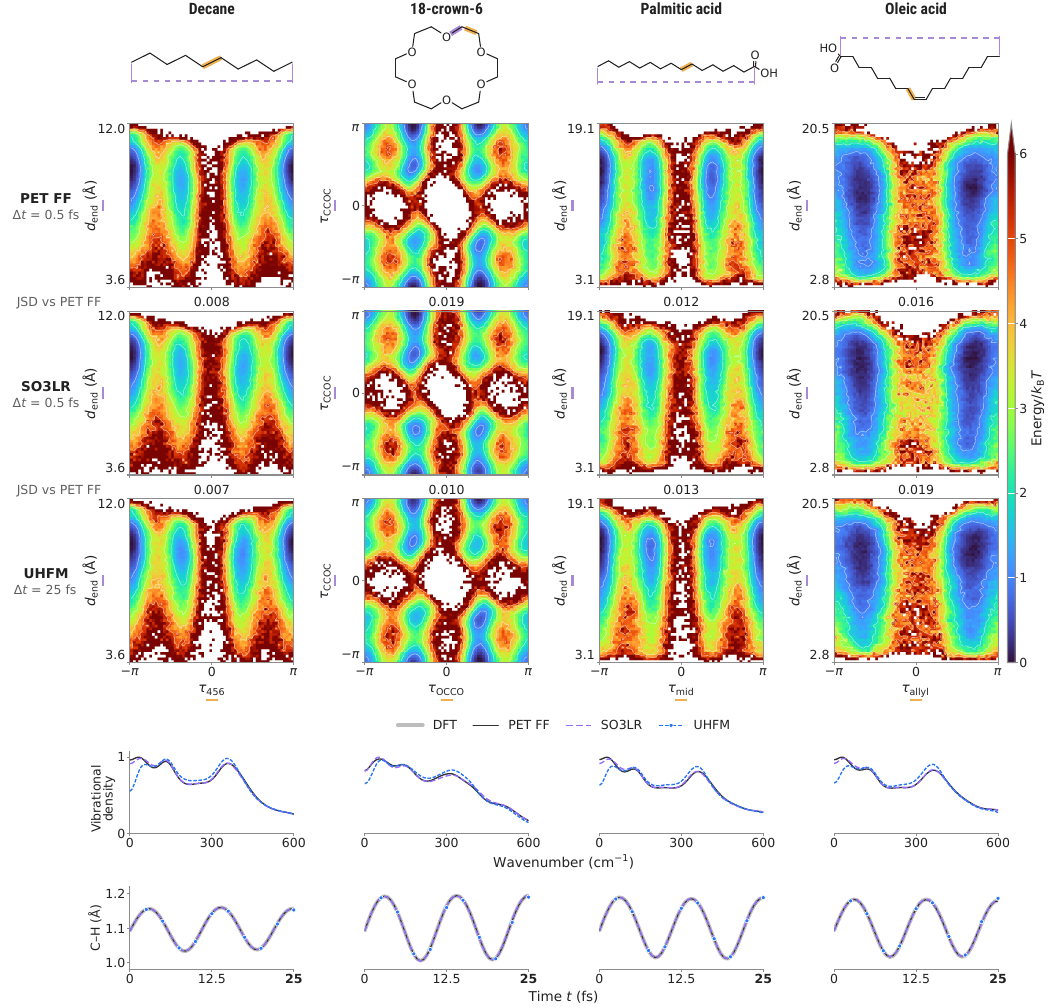}
\caption{Decane, 18-crown-6 and long-chain fatty acids. Chain conformations are described by a torsion and the end-to-end distance. Layout and conditions as in \cref{si:bio:fig:1}.}
\label{si:bio:fig:6}
\end{figure*}

\begin{figure*}[p]
\centering
\includegraphics[width=\linewidth]{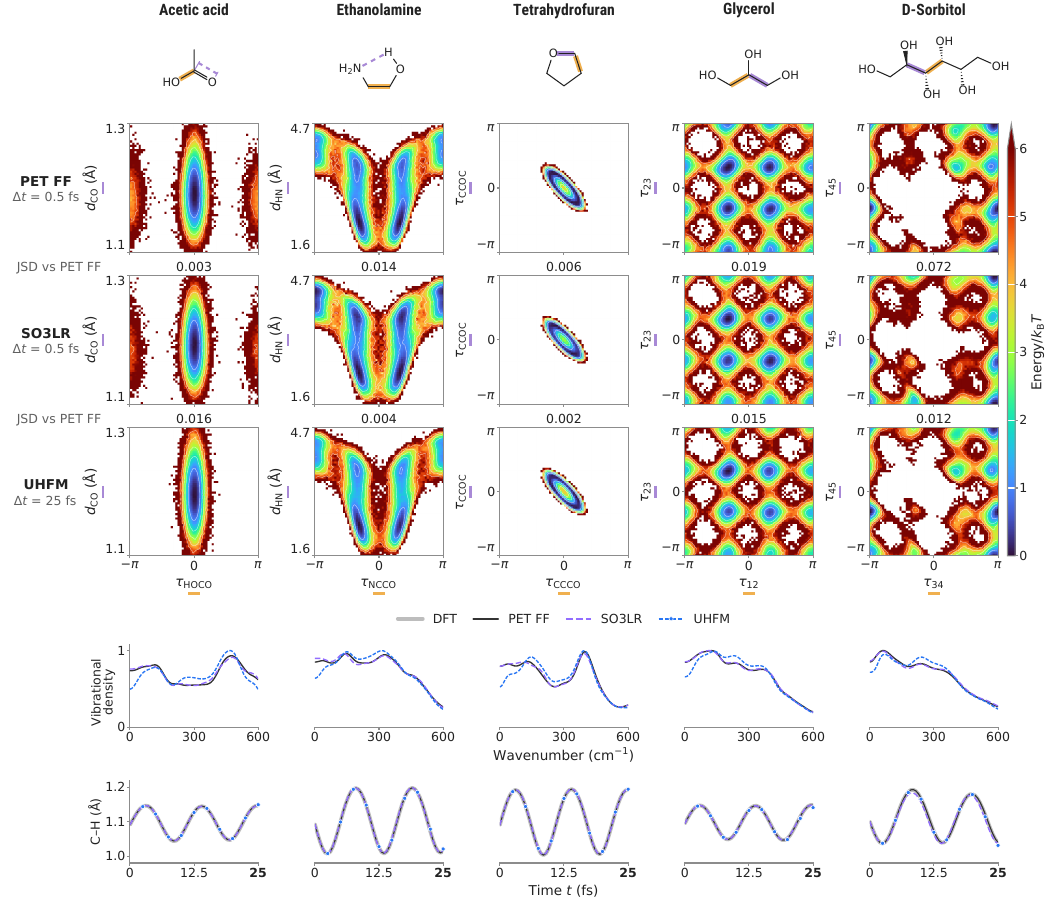}
\caption{Acetic acid, ethanolamine, tetrahydrofuran and polyols. The vertical axis shows the C=O bond length for acetic acid and the H$\cdots$N distance for ethanolamine. Layout and conditions as in \cref{si:bio:fig:1}.}
\label{si:bio:fig:7}
\end{figure*}

\begin{figure*}[p]
\centering
\includegraphics[width=\linewidth]{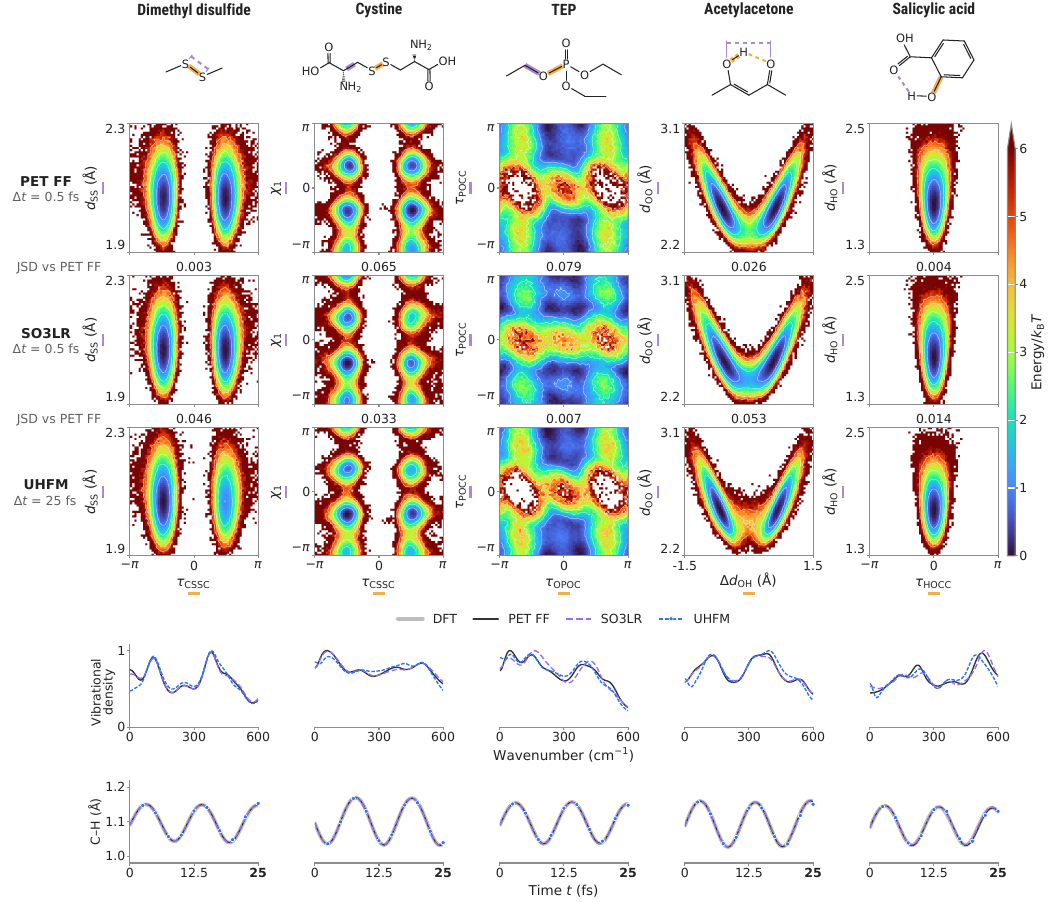}
\caption{Dimethyl disulfide, cystine, triethyl phosphate (TEP), acetylacetone and salicylic acid. For acetylacetone, the horizontal coordinate is the difference between the two O--H distances marked in amber. The vertical coordinate is the O--O distance. Layout and conditions as in \cref{si:bio:fig:1}.}
\label{si:bio:fig:8}
\end{figure*}

\Cref{fig:transferability} shows free-energy surfaces, vibrational spectra and one-step predictions for five of the 40 molecules.
\Cref{si:bio:fig:1,si:bio:fig:2,si:bio:fig:3,si:bio:fig:4,si:bio:fig:5,si:bio:fig:6,si:bio:fig:7,si:bio:fig:8}
show all 40 molecules by chemistry and size, with a shared layout defined in
\cref{si:bio:fig:1}.

\subsection{Water Transport through \texorpdfstring{$\beta$}{β}-Cyclodextrin} %
\begin{figure}[!htbp]
    \centering
    \includegraphics[width=\linewidth]{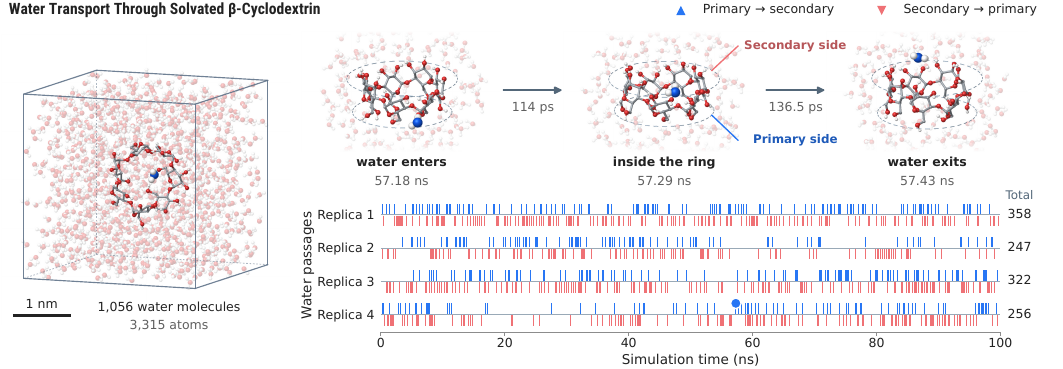}
    \caption{Water transport through solvated $\beta$-cyclodextrin. The snapshots follow the water molecule highlighted in blue through the ring. Each tick marks the first observed crossing of the ring midplane during a completed passage. Blue ticks above each line indicate passages from the primary to the secondary side, while coral red ticks below indicate the reverse direction. The blue dot in replica~4 marks the passage shown above.}
    \label{si:fig:beta-cyclodextrin}
\end{figure}

In \cref{sec:explicit-solvent}, we use solvated $\beta$-cyclodextrin to test the stability of long simulations. Here we describe how we count the water passages through its cavity.
We simulate four trajectories in parallel of a ring of seven glucose units in $1{,}056$ water molecules ($3{,}315$ atoms in total) at $300\,\mathrm{K}$ with a throughput of $\approx 139.1\,\mathrm{ns}/\mathrm{day}$ on a single H200 (total parallel throughput on $4\times$H200 $\approx 556.4\,\mathrm{ns}/\mathrm{day}$). 
Across the first $100\,\mathrm{ns}$ of each of the four replicas, we detect $1{,}183$ passages through the cavity (\cref{si:fig:beta-cyclodextrin}). We find $491$ passages from the primary to the secondary side (blue) and $692$ in the reverse direction (coral red). We count repeated passages by the same water molecule separately.

We define the cavity axis as the normal to the plane fitted to the seven glycosidic oxygen atoms. A passage starts and ends in bulk water on opposite sides of the ring, at least $2\,\text{\AA}$ beyond the respective rim and within $12\,\text{\AA}$ of the ring center. We require at least ten observations of the water oxygen between the rims, all within $4\,\text{\AA}$ of the axis. At every sampled frame during the passage, the two original hydrogens must lie $0.75$--$1.30\,\text{\AA}$ from that oxygen and closer to it than to any other oxygen. No other hydrogen may lie within $1.30\,\text{\AA}$ of that oxygen. We exclude passages with a change of periodic image, an inversion of the rims or a change of $0.5\,\text{\AA}$ or more in any host bond length relative to the initial structure.

\end{document}